\documentclass[11pt]{article}

\usepackage[T1]{fontenc}
\usepackage{lmodern}
\usepackage[margin=1in]{geometry}
\usepackage{amsmath,amssymb}
\usepackage{graphicx}
\usepackage{booktabs}
\usepackage{tabularx}
\usepackage{array}
\usepackage[expansion=false]{microtype}
\usepackage{setspace}
\usepackage{placeins}
\usepackage[font=small,labelfont=bf]{caption}
\usepackage[round,authoryear,sort]{natbib}
\bibpunct[, ]{(}{)}{;}{a}{}{,}
\usepackage[colorlinks=true,allcolors=black]{hyperref}
\usepackage[nameinlink,noabbrev]{cleveref}

\graphicspath{{./}}
\newcolumntype{Y}{>{\raggedright\arraybackslash}X}

\title{A dominant pattern of trip-distance redistribution during urban disaster recovery}
\author{%
Zhihang Liu\textsuperscript{1,\textdagger},
Mei-Po Kwan\textsuperscript{1,2,*},
Jinlin Wu\textsuperscript{3,\textdagger},
Winston Yap\textsuperscript{4},
Hao Li\textsuperscript{5}\\[0.6em]
\begin{minipage}{\dimexpr\textwidth-2\tabcolsep\relax}
\centering\small\setstretch{1.0}
\textsuperscript{1}Institute of Space and Earth Information Science, The Chinese University of Hong Kong, Shatin 999077, Hong Kong Special Administrative Region of China\\[0.3em]
\textsuperscript{2}Department of Geography and Resource Management, The Chinese University of Hong Kong, Shatin 999077, Hong Kong Special Administrative Region of China\\[0.3em]
\textsuperscript{3}Urban Governance and Design Thrust, The Hong Kong University of Science and Technology (Guangzhou), Guangzhou 511400, Guangdong, China\\[0.3em]
\textsuperscript{4}Systems Engineering, Cornell University, Ithaca 14853, New York, USA\\[0.3em]
\textsuperscript{5}Department of Geography, National University of Singapore, Singapore 117570, Singapore\\[0.5em]
\textsuperscript{\textdagger}These authors contributed equally to this work.\\
\textsuperscript{*}Corresponding author: Mei-Po Kwan (\href{mailto:mpk654@gmail.com}{\nolinkurl{mpk654@gmail.com}}).
\end{minipage}}
\date{}

\makeatletter
\newcommand{\ProvideExternalLabel}[3]{%
  \expandafter\gdef\csname r@#1\endcsname{{#3}{0}{#3}{}{}}%
  \expandafter\gdef\csname r@#1@cref\endcsname{{[#2][#3][]#3}{[0][0][]0}{}{}{}}%
}
\newcommand{\ProvideSplitExternalLabels}{%
  \ProvideExternalLabel{supp:study-design}{subsection}{S1}%
  \ProvideExternalLabel{supp:measurement-details}{subsection}{S2}%
  \ProvideExternalLabel{supp:quantity-spatial}{subsection}{S3}%
  \ProvideExternalLabel{supp:mode-details}{subsection}{S4}%
  \ProvideExternalLabel{supp:context-analysis}{subsection}{S6}%
  \ProvideExternalLabel{supp:record-selection}{subsubsection}{S2.1}%
  \ProvideExternalLabel{supp:distance-response}{subsubsection}{S2.3}%
  \ProvideExternalLabel{supp:time-comparison}{subsubsection}{S3.1}%
  \ProvideExternalLabel{supp:ordinary-calibration}{subsubsection}{S4.1}%
  \ProvideExternalLabel{supp:distance-benchmark}{subsubsection}{S5.1}%
  \ProvideExternalLabel{supp:structural-construction}{subsubsection}{S5.2}%
  \ProvideExternalLabel{supp:alternative-geography}{subsubsection}{S5.3}%
  \ProvideExternalLabel{tab:study-domains}{table}{S1}%
  \ProvideExternalLabel{tab:events}{table}{S2}%
  \ProvideExternalLabel{tab:seven-mode}{table}{S3}%
  \ProvideExternalLabel{tab:candidates}{table}{S4}%
  \ProvideExternalLabel{tab:ordinary-calibration}{table}{S5}%
  \ProvideExternalLabel{tab:context-support}{table}{S6}%
  \ProvideExternalLabel{tab:context-contrasts}{table}{S7}%
  \ProvideExternalLabel{tab:classical-contrasts}{table}{S8}%
  \ProvideExternalLabel{tab:classical-city-errors}{table}{S9}%
  \ProvideExternalLabel{tab:context-group-intervals}{table}{S11}%
  \ProvideExternalLabel{tab:context-levels}{table}{S12}%
}
\@ifundefined{AddToHook}{%
  \AtBeginDocument{\ProvideSplitExternalLabels}%
}{%
  \AddToHook{begindocument/end}{\ProvideSplitExternalLabels}%
}
\makeatother

\begin{document}
\maketitle

\begin{abstract}
Disaster recovery assessments often track whether everyday activity returns to pre-disaster levels. Activity levels alone, however, miss how far people travel and which neighborhoods they visit, leaving unclear which spatial shifts are shared across disasters and which diverge across communities. We develop a framework that jointly assesses activity levels, distances between consecutive non-home destinations (trip-distance distributions), and visited neighborhood incomes (visited socioeconomic contexts), scaling distances to each city's baseline percentiles for cross-city comparison. Grounded in the uncertain geographic context problem and the neighborhood effect averaging problem, we follow fixed resident panels to compare visited contexts across residential income groups. Across seven U.S. flood and hurricane events, activity levels within their normal range coexisted with shifts in trip-distance distributions and visited socioeconomic contexts. Although individual events shifted travel toward shorter or longer trips, a dominant redistribution pattern captured 71\% of 28-day trip-distance redistribution after equalizing event magnitudes. Combining residence--workplace geography with a distance shift reproduced this pattern (squared pattern similarity: 0.92) and reduced mean city-level error by 40\% relative to a distance shift alone. Yet this shared distance pattern did not imply uniform socioeconomic shifts across cities or income groups. Even where links between residential and visited contexts weakened most clearly, visited contexts converged toward the panel's residential mean in New Orleans but moved away from it in Detroit relative to preceding baseline changes. These findings separate shared spatial patterns from community-specific shifts to inform recovery monitoring and resilience planning.

\noindent\textit{Key Words: activity space; human mobility; neighborhood effect averaging; spatial interaction; urban resilience.}
\end{abstract}

\section{Introduction}
\label{sec:intro}

In cities, assessing how everyday functions recover after disasters informs emergency response, resource allocation and recovery planning. Disaster resilience research has correspondingly advanced our ability to assess infrastructure resilience \citep{bruneau2003framework}, map hazards and damage using remote sensing and crowdsourced imagery \citep{liu2027geophysadapter,li2025cross,li2026smart,li2026photomappers}, track population movements \citep{bengtsson2011improved}, and monitor community recovery \citep{hong2021measuring,podesta2021quantifying}. Yet disaster-mobility studies vary widely across hazards, geographic settings and methods, limiting cross-event synthesis \citep{huang2025disastermobility}. Building a broader understanding of how urban life is sustained across cities and disasters therefore requires identifying which recovery features are shared and which are event-specific.

Mobility-based recovery studies commonly evaluate community recovery by tracking activity levels, the amount of recorded everyday activity such as visits to points of interest, against a pre-event baseline period \citep{hong2021measuring,podesta2021quantifying}. However, such activity-level trajectories omit both the distances people travel between activity locations and the socioeconomic attributes of visited places. This omission matters because everyday urban functions are sustained through activities such as working, shopping and using services across different locations \citep{geurs2004accessibility,kwan1998spacetime}. Daily trips link these locations and expose residents to social and environmental contexts beyond their residential neighborhoods \citep{kwan2012uncertain,cagney2020urban}. When disasters disrupt trips and alter where activities occur \citep{haraguchi2022human,huang2025disastermobility}, the socioeconomic characteristics of visited neighborhoods (which we call visited socioeconomic context) can change even if residential locations remain fixed. Relying on residential neighborhoods alone therefore gives an incomplete view of recovery contexts, reflecting the uncertain geographic context problem (UGCoP) \citep{kwan2012uncertain}. Assessing the recovery of everyday functions thus requires examining not only how much activity resumes, but also how trip distances and visited socioeconomic contexts change.

Even when activity levels remain within their normal range, disasters can reshape the distances people travel between everyday destinations. Prior studies capture spatial disruptions across several contexts: movements between consecutive geotagged Twitter records shortened during the first 24 hours of Hurricane Sandy in New York City \citep{wang2014sandy}. During COVID-19 in Germany, long-distance mobility stayed more suppressed than short-distance mobility even as total trips neared pre-pandemic levels \citep{schlosser2020covid}. Related network studies trace COVID-19 restaurant closures \citep{liu2023economicresilience}, disruption propagation through shared visitation \citep{yabe2025behaviour}, and recovery diffusion after Hurricane Ida \citep{liu2025business}. Yet these studies focus on acute initial hours, pandemic restrictions or inter-place visitation networks rather than how disasters redistribute everyday non-home travel distances relative to baseline. Retaining the full trip-distance distribution is essential because trips between activity locations depend on opportunity layout and time and transport constraints \citep{geurs2004accessibility,kwan1998spacetime}, including how modes such as public transit and bike sharing connect \citep{liu2024multimodal}. When closed destinations, damaged roads or longer travel times alter those constraints, resumed activity can shift toward nearby opportunities, more distant substitutes, or both, changing the conditions supporting everyday functions without an equivalent change in activity level \citep{vanwee2019substitutability}.

Because such shifts can move in opposite directions across cities, shortening trips where damage restricts travel and lengthening them where residents rely on more distant substitutes \citep{haraguchi2022human,huang2025disastermobility}, individual cases can appear purely local, leaving unclear whether distance redistribution reflects only event-specific disruption or follows a shared spatial pattern across disasters. Prior disaster-mobility research documents regularities in other movement dimensions, from how emergency managers guide initial resident re-entry after Superstorm Sandy \citep{manandhar2021returnentry} to recurring trajectories in population recovery and maximum distance from home across disasters \citep{yabe2020recovery}. Other studies identify spatiotemporal regularities in county-level indicators, including home dwell time, an in-person work proxy and flows within, into and out of counties \citep{li2022spatiotemporal}, as well as distance decay in inter-neighborhood mobility correlations across U.S. metropolitan areas \citep{li2026spatialreach}. However, these studies focus on re-entry, distance from home, county indicators or spatial correlations, leaving open whether inter-destination trip distances follow a shared cross-disaster redistribution pattern despite contrasting directions and sizes. We argue that uncovering and explaining any shared pattern requires accounting for city-specific urban structure, because typical trip distances differ across cities and reflect opportunity layout, distance decay and intervening opportunities \citep{noulas2012cities,lenormand2016systematic,simini2012universal}. Once distance shifts are compared on each city's own baseline scale, even disasters pushing travel in opposite directions may share a common redistribution pattern shaped by urban geography, providing a structural basis for cross-city comparison rather than isolated case description.

Trip distances alone, however, cannot reveal the socioeconomic contexts of visited neighborhoods, nor how contextual shifts vary across residential groups. Prior disaster research documents pronounced socioeconomic and racial disparities in disruption, recovery capacity and evacuation, as during Hurricane Harvey \citep{hong2021measuring}. In urban mobility research, experienced income segregation captures the socioeconomic composition of visitors at shared venues \citep{moro2021mobility}, while the neighborhood effect averaging problem (NEAP) highlights how daily mobility can attenuate residential contrasts when residents visit more similar places \citep{kwan2018neap}. Yet existing work rarely isolates changes in the fixed socioeconomic attributes of visited neighborhoods during disaster recovery, nor tests whether a flatter residential--visited relationship signals convergence or asymmetric movement away from a common level. Holding pre-event neighborhood attributes fixed is necessary to separate shifts in destination choice from income change, distinguishing visited-place context from visitor-based segregation. Because overall averages can conceal opposing shifts across lower- and higher-income residents, evaluating post-disaster NEAP dynamics also requires examining how visited contexts change across residential income groups.

To address these gaps, our goal is to jointly assess activity levels, trip-distance distributions and visited socioeconomic contexts during urban disaster recovery, distinguishing spatial patterns shared across disasters from changes specific to individual cities or residential groups. We develop an integrated framework (\cref{fig:framework}) and apply it to seven U.S. metropolitan flood and hurricane events (2020--2024) by combining large-scale mobile location records, census employment commuting data and neighborhood household income estimates. By pairing a standardized cross-city comparative design with temporal applications of the UGCoP and NEAP, this study extends disaster recovery assessment beyond the amount of resumed activity to the spatial and socioeconomic geography sustaining everyday life. Separating shared spatial patterns from city-specific and group-specific shifts further offers a transferable diagnostic basis for post-disaster monitoring and urban resilience planning.

\section{Conceptual framework}

\begin{figure}[!htb]
\centering
\includegraphics[width=\textwidth,height=0.82\textheight,keepaspectratio]{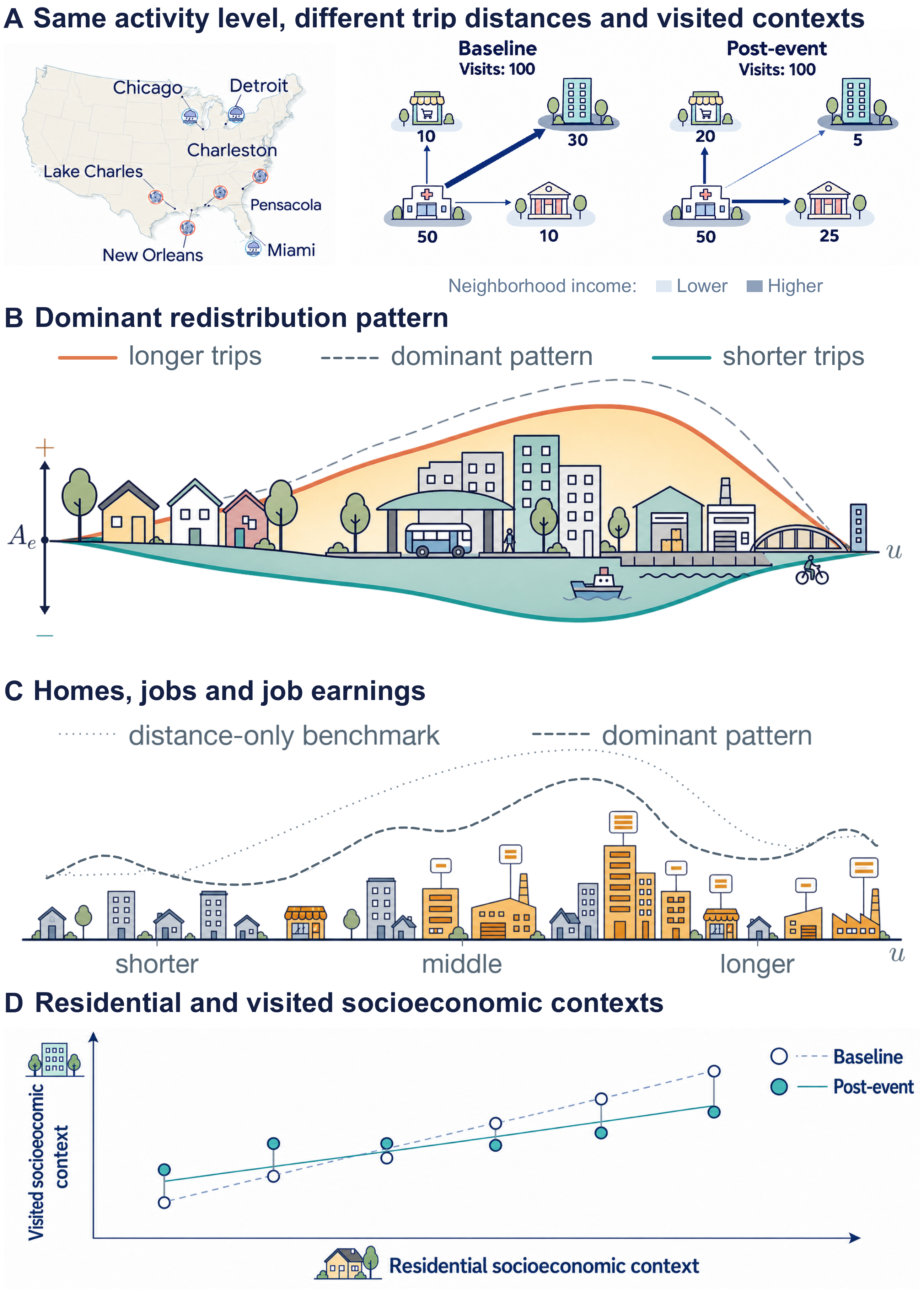}
\caption{\textbf{Study framework:} (A) Study cities and an illustrative comparison of trip distances and visited socioeconomic contexts at the same activity level. (B) A dominant redistribution pattern with event-specific direction and size. (C) Residence--workplace geography and job earnings. (D) Baseline and post-event relationships between residential and visited socioeconomic contexts. Activity scenes, curves and markers are schematic; arrow widths in A indicate relative trip frequency.}
\label{fig:framework}
\end{figure}

Disasters can change where people go and how far they travel \citep{wang2014sandy,haraguchi2022human}. Even when the total number of trips nears its baseline, shorter and longer trips can recover at different rates \citep{schlosser2020covid}. Changes in the places visited can also alter the socioeconomic contexts encountered, even when residential locations remain fixed. Our conceptual framework therefore examines activity levels, trip-distance distributions and visited socioeconomic contexts jointly, linking recovery assessment to the UGCoP (\cref{fig:framework}). This section defines each concept and explains why it matters; the Data and methods section specifies its measurement.

\subsection{Activity level and trip-distance distributions}

Recovery assessment requires a reference for normal conditions: here, the baseline period covers the seven weeks before each event, separated from the event by a one-week buffer, and its normal range is the range of variation across the seven-day periods within it. Within this reference, the activity level records how much everyday activity occurs, and recovery in activity level refers to its return to the normal range after leaving it; an activity level that never leaves this range does not need to recover. Sustaining everyday functions, however, can also involve adaptation, that is, adjustments that preserve desired functions \citep{meerow2016defining} by reorganizing the trips that support daily activity. Because everyday activities depend on opportunities that people can reach and use within temporal and transport constraints \citep{kwan1998spacetime,geurs2004accessibility}, disasters that alter destination availability and travel conditions \citep{haraguchi2022human,huang2025disastermobility} change which trips remain feasible, reshaping activity patterns through trips of different lengths and visits to alternative destinations \citep{vanwee2019substitutability}.

Activity level alone does not describe the distances among activity locations (\cref{fig:framework}A). Urban mobility studies capture these spatial relationships through the distribution of distances between successive visited places \citep{noulas2012cities}. Each inter-destination trip (hereafter, trip) links two consecutive retained non-home destinations of the same person on the same day (analogous to non-home-based trips in transport studies); because home visits are excluded, the measure reflects how people move among destinations rather than how far they travel from home. Whereas space-time accessibility describes the opportunities a person can reach under time and travel constraints \citep{kwan1998spacetime}, the trip-distance distribution (known as the trip-length distribution in transport research) captures the great-circle distances between these consecutive non-home destinations. Changes in this distribution show which distance ranges gain or lose trip shares, including offsetting shifts that leave the mean distance unchanged, and can thus guide further investigation of destination availability, substitution and altered travel conditions after a disaster. Comparing activity levels and trip-distance distributions with their normal ranges over the same post-event week therefore captures both the amount of activity and the distances of its trips.

\subsection{Redistribution patterns and geographic references}

Trip-distance changes can differ not only in direction and size, but also in pattern: how changes are distributed across distance ranges. Because cities have different typical trip distances \citep{noulas2012cities}, corresponding distance ranges are defined by the baseline distance percentile, a city-specific scale ranking each distance by the share of shorter baseline trips. For example, the 75th baseline percentile is the distance exceeded by one quarter of baseline trips, whatever its length in kilometers. At each percentile, the distance redistribution curve records how much the post-event share of trips longer than that distance differs from the baseline share; positive values indicate a shift toward longer trips, and negative values indicate a shift toward shorter trips. Removing direction and size yields the redistribution pattern, the curve's shape, allowing similar patterns to appear with opposite directions or different sizes. Across all events, the single shape that best represents these curves is the dominant redistribution pattern, with each event's pattern score giving its direction and size along that pattern and residuals capturing departures from it (\cref{fig:framework}B). We then test whether a dominant pattern recurs more strongly across disasters than among baseline placebo episodes (pseudo-events constructed within baseline periods), and evaluate how closely geographic and distance-only descriptions reproduce it.

The density and spatial arrangement of activity locations provide a geographic reference for trip distances \citep{noulas2012cities}. A geographic reference is the trip-distance distribution implied by where opportunities are located and how a spatial interaction model connects them: the uniform opportunity reference reflects the layout of opportunity locations alone, gravity adds distance decay, and extended radiation accounts for intervening opportunities \citep{lenormand2016systematic,simini2012universal}. Opportunity layout alone, however, does not determine post-event trip distances: altered travel and access conditions can favor shorter or longer trips within the same spatial arrangement. The opportunity--distance model therefore describes the post-event distribution with two components that can reinforce or offset one another: a movement of the baseline distribution toward the uniform opportunity reference, and an additional shift toward longer or shorter trips. Because homes and workplaces anchor nonemployment activity spaces \citep{kwan1999homework} and evidence from food-related travel in Singapore links trip distances to origin and destination conditions \citep{tan2020foodtravel}, we construct these geographic references for inter-destination trips from residence--workplace geography, with jobs representing opportunities (\cref{fig:framework}C).

\subsection{Visited socioeconomic contexts and neighborhood effect averaging}

Trip-distance distributions do not describe the socioeconomic attributes of the places visited, so similar redistribution patterns can be associated with different visited contexts. As an initial bridge between distance ranges and socioeconomic structure, prior work compares commuting distances across jobs with different earnings \citep{blumenberg2023commute}; we therefore use commuting-distance profiles by job earnings (hereafter, job-earnings profiles) to describe how jobs across earnings levels are distributed across commuting distances (\cref{fig:framework}C). Job-earnings profiles, however, reflect citywide opportunity structure rather than which neighborhoods individual residents actually visit. Because visited contexts depend on both destination attributes and how visits are distributed among places, daily mobility can bring residents into contexts beyond their residential neighborhoods, as the UGCoP emphasizes \citep{kwan2012uncertain}. In this study, we define a person's residential socioeconomic context as the log median household income of their home neighborhood, and their visited socioeconomic context (a measure of activity-space exposure) as the average log median household income of the neighborhoods they visit. Neighborhood income captures one socioeconomic dimension of these contexts, distinct from job earnings.

These contextual changes need not be shared equally across residential contexts, because the costs of reaching opportunities impose different constraints on people with different resources \citep{liu2020jobaccessibility}. The NEAP describes how mobility can attenuate residential contextual contrasts at the population level \citep{kwan2018neap}. Evidence from Hong Kong shows that stronger averaging of urban-service exposure arises where diverse services are spatially dispersed and accessible during daily activities, with outcomes varying across residential contexts \citep{cui2026sampling}. Changes in visited contexts after a disaster may therefore alter this averaging.

Evaluating how disasters alter neighborhood effect averaging requires looking beyond an overall mean to the broader relationship between residential and visited contexts. The residential--visited context slope describes how differences in residential context relate to differences in visited context across residents. On the log-income scale used here, a slope of one means that a 0.1-unit difference in residential context corresponds to a 0.1-unit difference in fitted visited context; a slope below one is consistent with neighborhood effect averaging. For the same residents at fixed residential contexts, a common shift in visited context changes the mean without changing the slope, whereas shifts that differ across residential contexts can change the slope with little change in the mean. A flatter slope, however, does not by itself show that visited contexts have converged toward a common level, here the panel's residential mean. The dispersion ratio (the spread of visited contexts relative to residential contexts) and the mean absolute deviation from the panel's residential mean together distinguish convergence toward that mean from other shifts. Comparisons across residential income terciles (three equal-sized groups of residents defined by home-neighborhood income) then show which groups' visited contexts changed (\cref{fig:framework}D). Evaluating both dimensions over the same post-event week links city-level trip distances with these resident-level contextual changes.

\clearpage

\section{Data and methods}

\begin{figure}[!htb]
\centering
\includegraphics[width=\textwidth]{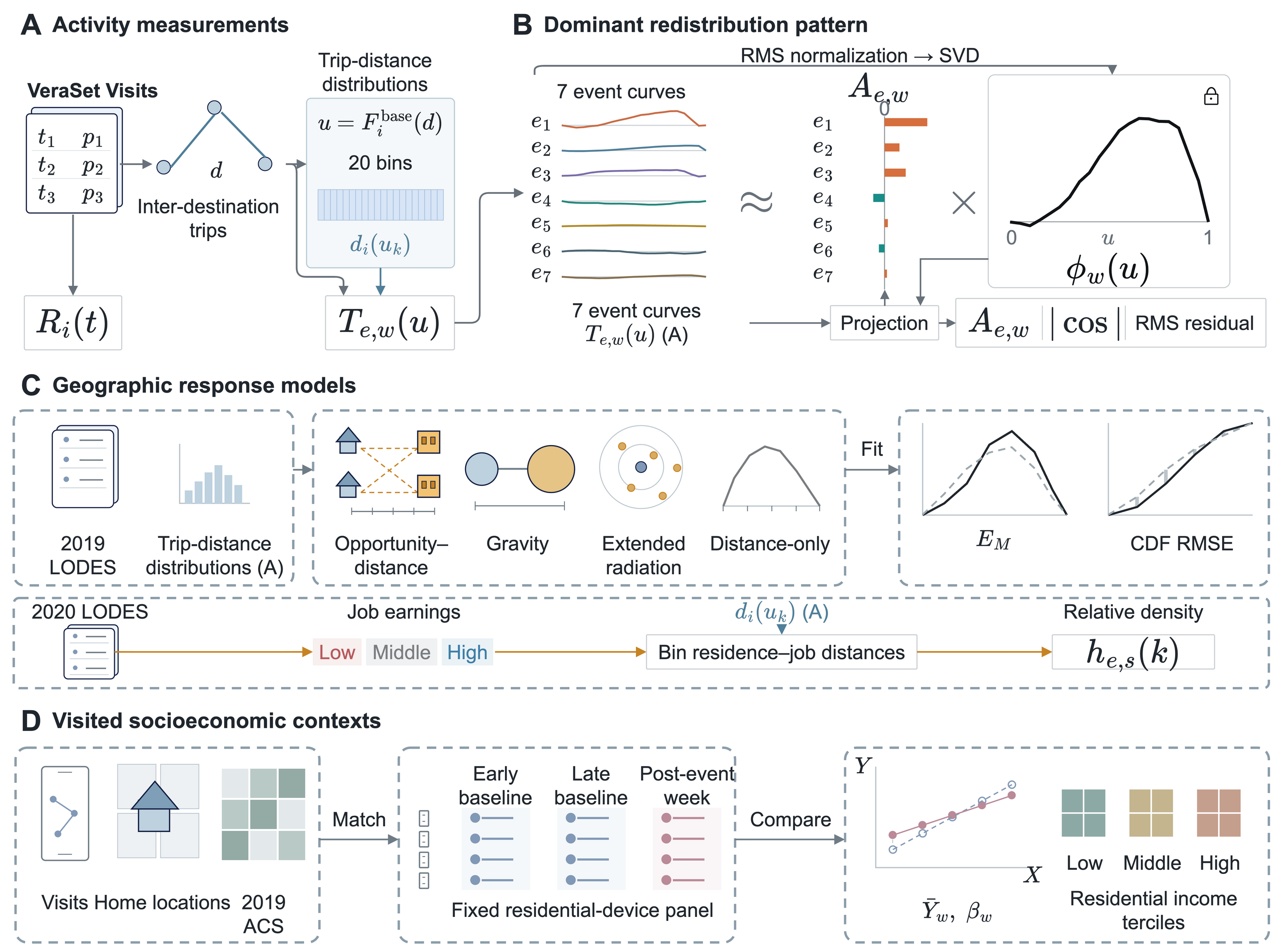}
\caption{\textbf{Analytical workflow:} (A) Measurement of activity-level responses and distance redistribution curves. (B) Estimation of the dominant redistribution pattern across events. (C) Comparison of geographic response models and construction of job-earnings profiles. (D) Comparison of visited socioeconomic contexts within fixed residential-device panels and across residential income terciles. Curves and bars in B are data-derived; other graphics illustrate the workflow.}
\label{fig:analytical-workflow}
\end{figure}

As discussed in the \nameref{sec:intro}, our goal is to jointly assess activity levels, trip-distance distributions and visited socioeconomic contexts during recovery, identifying which spatial patterns are shared across disasters and which changes are event- or group-specific (\cref{fig:analytical-workflow}). Our four-step workflow links these dimensions sequentially: Step 1 extracts daily activity-level responses and baseline-percentile distance redistribution curves (\cref{fig:analytical-workflow}A); Step 2 decomposes these seven curves into a dominant redistribution pattern and event-specific scores (\cref{fig:analytical-workflow}B); Step 3 tests how geographic response models reproduce that pattern and maps job-earnings profiles across distances (\cref{fig:analytical-workflow}C); and Step 4 tracks visited socioeconomic contexts across residential income terciles in the same post-event week (\cref{fig:analytical-workflow}D).

We apply this workflow to seven U.S. weather disasters (2020--2024), combining four Gulf and Atlantic coast hurricanes (Lake Charles and New Orleans in Louisiana, Pensacola in the western Florida Panhandle, and Charleston in South Carolina) with three urban floods (Detroit and Chicago in the Great Lakes region, and Miami-centered South Florida on the Atlantic coast). This contrast tests which spatial patterns hold across coastal hurricanes and urban floods when travel conditions and destination availability are disrupted. Each event is analyzed within a fixed metropolitan domain of central counties (Supplementary Section~\ref{supp:study-design} and Table~\ref{tab:study-domains}).

All windows are anchored to each event's local event date $D$ (Supplementary Table~\ref{tab:study-domains}), with a 49-day baseline ($D-56$ to $D-8$) and a seven-day buffer ($D-7$ to $D-1$). Step 2 uses the 14- and 28-day post-event windows ($D$--$D+13$ and $D$--$D+27$), with the 28-day window supplying Step 3's target; Steps 1 and 4 align on the final post-event week ($D+21$--$D+27$).

\subsection{Data sources}

Because comparing activity levels, trip-distance redistribution, geographic structure and visited socioeconomic contexts across seven disasters requires aligned records of observed mobility, urban opportunity layout, residential anchors and neighborhood attributes, multi-source data form an essential foundation for our four-step workflow. Accordingly, we integrate four complementary datasets: commercial mobile visit records (VeraSet Visits) for Steps 1 and 4, U.S. Census Bureau employment commuting flows (LODES, 2019 and 2020) for Step 3, pre-event inferred residential locations (VeraSet Home Location) for Step 4, and neighborhood household income estimates from the U.S. Census Bureau's American Community Survey (ACS) for Step 4.

To measure daily activity levels and inter-destination trip distances within the same cities and weeks, and to link residents' visits to destination attributes, our workflow requires device-level, time-ordered visit records spanning both baseline and post-event periods. Prior studies have used mobile location data to assess disaster resilience \citep{haraguchi2022human}. In metropolitan Houston, mobile-device locations \citep{hong2021measuring} and point-of-interest visits \citep{podesta2021quantifying} have been used to assess disruption and recovery around Hurricane Harvey. We therefore use VeraSet Visits data, accessed through Dewey Data Inc., to supply recorded visits for both the city-level and fixed panel analyses in Steps 1 and 4 (\cref{fig:analytical-workflow}A,D). The product associates pseudonymous mobile advertising device identifiers with timestamped visits to identified places \citep{veraset_visits_dewey,veraset_visits_documentation}. We use daily partitions covering the baseline and post-event analysis dates (Supplementary Section~\ref{supp:record-selection}). Because phone ownership and the spatial and temporal coverage of mobile location data vary across places and dates, these estimates describe visits recorded in this panel rather than the full population \citep{wesolowski2013biases,li2024bias}.

To test whether city-specific residence--workplace geography explains the dominant redistribution pattern, and to link distance ranges to the earnings structure of job opportunities, Step 3 requires an independent, block-level layout of homes and workplaces together with observed commuting counts and job earnings. Prior studies have used the U.S. Census Bureau's Longitudinal Employer-Household Dynamics Origin--Destination Employment Statistics (LODES) to evaluate spatial interaction models \citep{morton2018boost} and compare commuting distances across job-earnings categories \citep{blumenberg2023commute}. We therefore draw on 2019 all-jobs (JT00) main and auxiliary origin--destination (OD) files from LODES version 8.4 for the principal model comparison (\cref{fig:analytical-workflow}C) \citep{uscensus_lodes84}. The OD files provide job counts for residence--workplace Census block pairs, and separate state geographic crosswalks supply representative block coordinates. We retain flows with at least one end in the metropolitan domain to build the uniform opportunity reference within common groups (strata) defined by state pair and domain membership and to calibrate the gravity and extended-radiation parameters from observed 2019 OD counts. In addition, to construct job-earnings profiles, we use 2020 LODES version 8 data \citep{uscensus_lodes8_data} and the three monthly job-earnings categories specified in the LODES field documentation \citep{uscensus_lodes_schema}; the 2020 same-state files also supply fixed geographic references for a supplementary placebo comparison (Supplementary Section~\ref{supp:alternative-geography}).

To follow the same residents over time with a consistent residential assignment, Step 4 uses home locations established before the baseline period. Disaster recovery studies have used inferred pre-event home locations to measure displacement and return \citep{yabe2020recovery,hong2021measuring}. Inferred home locations also link visitors to their residential neighborhoods in studies of urban segregation \citep{moro2021mobility}. Accordingly, we obtain each pseudonymous device's pre-event home Census block group (CBG) from pre-event monthly snapshots of the VeraSet Home Location product \citep{veraset_home_documentation} (Supplementary Section~\ref{supp:context-analysis}).

To evaluate whether shifts in visited destinations alter residents' socioeconomic exposure independently of changes in neighborhood incomes themselves, Step 4 requires a consistent, pre-event measure of neighborhood socioeconomic status held fixed across all comparison windows. Activity-space research motivates examining the contexts people encounter beyond their residential neighborhoods \citep{cagney2020urban}. Prior studies combine mobility records with census income measures to compare different residential areas or income groups \citep{hong2021measuring,moro2021mobility}. To characterize both residential and visited neighborhoods, we link reported 12-digit VeraSet CBG codes directly to fixed 2010-vintage 2015--2019 American Community Survey (ACS) five-year median household income in 2019 inflation-adjusted dollars (table B19013), referred to here as neighborhoods, without a census-vintage crosswalk \citep{uscensus_acs2019_income}; unmatched CBGs are treated as missing rather than imputed, with visit-level income matching reaching 85.4--97.8\% across all event-windows (Supplementary Section~\ref{supp:context-analysis}). Because this pre-event attribute is held fixed across windows, changes in visited socioeconomic context isolate changes in which neighborhoods are visited, and both residential and visited socioeconomic contexts characterize the neighborhoods of homes and recorded visits rather than residents' own incomes.

\subsection{Step 1: Activity level and trip-distance distributions}

To test whether activity levels and trip distances diverge within the same city and week, Step 1 took the daily VeraSet Visits records in each metropolitan domain $i$ and produced two outputs: the daily activity-level response $R_i(t)$ and the baseline-percentile distance redistribution curve $T_{i,w}(u)$ (\cref{fig:analytical-workflow}A). To focus on everyday non-home activity, eligible visits were restricted to non-home visits with valid device and place identifiers and visit durations (dwell times) of 10 to 600 minutes. To scale metropolitan visit counts by the volume of recorded visits nationwide on each date, we defined the activity level $q_i(t)$ as the number of eligible visits in the metropolitan domain per million eligible visits nationwide on date $t$. To control for weekday differences, the baseline reference $q_i^{\mathrm{base}}(w_t)$ was the median across the seven baseline dates sharing $t$'s weekday $w_t$, giving the activity-level response in percent as
\begin{equation}
R_i(t)=100\left\{\frac{q_i(t)}{q_i^{\mathrm{base}}(w_t)}-1\right\}.
\end{equation}

To measure distances between activity locations rather than distances from home, we constructed inter-destination trips from each device's complete device-day sequence, the time-ordered set of all eligible visits by one device on one local date. Inter-destination trips were transitions between consecutive retained eligible non-home visits at distinct place identifiers no more than six hours apart (constructed after excluding home-labeled and out-of-range dwell records, without using excluded records as sequence breaks), with at least one endpoint inside the metropolitan domain, measured as great-circle distances between recorded endpoint coordinates. To give each contributing device-day equal weight, its $n$ retained trips each received weight $1/n$ (Supplementary Section~\ref{supp:measurement-details}).

To define the city-specific distance cutpoints, daily trip-distance distributions were normalized to sum to one and averaged with equal weight across the 49 baseline dates. To compare cities with different typical trip distances \citep{noulas2012cities}, each trip distance $d$ was mapped to its baseline distance percentile
\begin{equation}
u=F^{\mathrm{base}}_i(d), \qquad 0\leq u\leq 1,
\label{eq:u}
\end{equation}
where $F_i^{\mathrm{base}}$ is the empirical cumulative distribution function (CDF) of the averaged baseline distribution. For example, $u=0.75$ corresponds to the distance exceeded by one quarter of baseline trips. The baseline distribution was partitioned into twenty 5-percentile distance bins, each holding 5\% of baseline trips, with 19 interior cutpoints $d_i(u_k)$ at $u_k=k/20$, $k=1,\ldots,19$.

Because a mean distance can conceal offsetting changes, we retained the full distribution of trip distances. Using the fixed distance cutpoints, we compared each date's observed distribution with a baseline reference formed from the median of the nationally scaled trip totals in each distance bin across the seven baseline dates with the same weekday. Let $F^{\mathrm{obs}}_{i,t}$ and $F^{\mathrm{base}}_{i,w_t}$ denote their CDFs after each 20-bin distribution was normalized to sum to one (exact formulas shared with Step 3 in Supplementary Section~\ref{supp:distance-response}). For a post-event window $w$, the distance redistribution curve is the mean difference between the baseline-reference and observed CDFs:
\begin{equation}
T_{i,w}(u_k)=\frac{1}{|w|}\sum_{t\in w}
\left[
F^{\mathrm{base}}_{i,w_t}\{d_i(u_k)\}
-F^{\mathrm{obs}}_{i,t}\{d_i(u_k)\}
\right].
\label{eq:tw}
\end{equation}
Here, $|w|$ is the number of dates in the window. Because the difference between the two CDFs at a cutpoint equals the observed minus baseline share of trips longer than that cutpoint, positive values indicate a shift toward longer trips and negative values indicate a shift toward shorter trips. For example, $T_{i,w}(0.75)=0.03$ indicates that the average share of trips longer than the baseline 75th-percentile distance exceeded the baseline reference by three percentage points. Because both distributions sum to one, the endpoints are fixed at $T_{i,w}(0)=T_{i,w}(1)=0$.

For the same-week comparison, we evaluated activity level and the distance redistribution curve over days 21--27. Each was compared with its normal range, the minimum--maximum range across all 43 complete seven-day windows in the 49-day baseline period; the normal range of the distance redistribution curve was evaluated at each distance cutpoint (Supplementary Section~\ref{supp:time-comparison}). Because each event corresponds to one metropolitan domain, we write $T_{e,w}(u)$ for its 14- and 28-day curves passed to Step 2 (\cref{fig:analytical-workflow}B).

\subsection{Step 2: Dominant redistribution pattern and placebo comparison}

To test whether contrasting post-event distance shifts share a recurring pattern across disasters, Step 2 took the seven event curves $T_{e,w}(u)$ from Step 1 as input (\cref{fig:analytical-workflow}B). Because directly averaging directional curves can cancel responses with similar shapes but opposite directions while large responses can dominate an unscaled comparison, we separated the redistribution pattern from event-specific direction and size by approximating each \mbox{curve as}
\begin{equation}
T_{e,w}(u)\approx A_{e,w}\phi_w(u).
\label{eq:mode}
\end{equation}
Here, $\phi_w(u)$ is the dominant redistribution pattern, and $A_{e,w}$ is the pattern score of event $e$ in window $w$.

To give each event equal weight in estimating the dominant pattern, each curve was divided by its root-mean-square (RMS) magnitude across the 19 cutpoints, giving a scaled curve. For each response window, singular value decomposition (SVD) of the seven scaled curves yielded the leading right singular vector, that is, the first mode \citep{eckart1936approximation}. This vector was oriented to have a positive mean across the 19 cutpoints and scaled to unit RMS to obtain the dominant pattern. Its explained share is the fraction of the scaled curves' summed squared values that it captures; because the SVD is uncentered, this share is not a share of variance (Supplementary Section~\ref{supp:mode-details}).

Using the dominant pattern, we calculated pattern scores from the original, unscaled curves $T_{e,w}$. The pattern score, the event's loading on the dominant pattern, was the average product of the curve and the scaled pattern $\phi_w$:
\begin{equation}
A_{e,w}=\frac{1}{19}\sum_{k=1}^{19}T_{e,w}(u_k)\phi_w(u_k).
\end{equation}
Because $\phi_w$ has a positive mean, positive scores indicate shifts toward longer trips and negative scores indicate shifts toward shorter trips. The absolute score measures the RMS size of the response along the dominant pattern. To quantify event-specific departures, we measured pattern similarity as the absolute cosine between $T_{e,w}$ and $\phi_w$ (a value of one indicates the same pattern) and summarized the uncaptured response by the RMS magnitude of the residual curve $T_{e,w}(u)-A_{e,w}\phi_w(u)$ (Supplementary Table~\ref{tab:events}).

To assess cross-event similarity beyond the joint fit, leave-one-event-out (LOEO) analysis compared each event curve with a dominant pattern estimated from the other six events using the same absolute cosine (Supplementary Table~\ref{tab:seven-mode}).

To compare the cross-event consistency of post-event responses with that arising without a disaster, we benchmarked the post-event curves against baseline placebo episodes, pseudo-events placed entirely within the baseline period. Using the same distance cutpoints, each actual or placebo episode matched a seven-day reference, a seven-day buffer and a non-overlapping 14- or 28-day response. We enumerated all same-weekday placebo combinations available within the 49-day baseline period and repeated the same SVD and LOEO procedures, comparing the explained share and the mean LOEO squared pattern similarity (Supplementary Section~\ref{supp:ordinary-calibration}). The 28-day dominant pattern $\phi_{28}(u)$ supplied the target for the principal model comparison in Step 3.

\subsection{Step 3: Geographic response models and job-earnings profiles}

To test how closely city-specific residence--workplace geography and a distance shift explain the 28-day dominant pattern from Step 2 and the individual event curves from Step 1, Step 3 combined 2019 LODES employment data with four models: distance-only, gravity, extended-radiation and opportunity--distance (\cref{fig:analytical-workflow}C). The uniform opportunity reference paired occupied residence and job Census blocks with equal weight within groups (strata) defined by state pair and domain membership, preserving each stratum's observed employment total while excluding same-block pairs. Gravity combined employment at both ends with exponential distance decay \citep{lenormand2016systematic}, whereas extended radiation represented intervening opportunities \citep{simini2012universal,yang2014limits}. We fitted three gravity parameters and one extended-radiation parameter per city to 2019 OD counts. The uniform opportunity reference required no calibration (Supplementary Section~\ref{supp:structural-construction}).

Each geographic reference $M$ supplied a distance distribution $m_{e,M}(k)$, summing to one, over the 20 fixed baseline distance bins for event $e$. Let $b_e(k)$ be the weekday-matched baseline reference share averaged over the 28 response dates. Defining the geographic score $g_{e,M}(k)=m_{e,M}(k)/b_e(k)-1$ (positive in bins where the reference places more trips than the baseline) and bin midpoint $u_k^{\mathrm{mid}}=(k-0.5)/20$, the geographic response models updated the baseline distribution as
\begin{equation}
p_{e,M}(k;\theta,\eta)=
\frac{b_e(k)\exp\{\theta g_{e,M}(k)+\eta u_k^{\mathrm{mid}}\}}
{\sum_{h=1}^{20}b_e(h)\exp\{\theta g_{e,M}(h)+\eta u_h^{\mathrm{mid}}\}}.
\label{eq:geographic-response}
\end{equation}
The geographic coefficient $\theta$ shifts the baseline distribution toward ($\theta>0$) or away from ($\theta<0$) the geographic reference, whereas the distance coefficient $\eta$ shifts trips toward longer ($\eta>0$) or shorter ($\eta<0$) distances (mathematical interpretation in Supplementary Section~\ref{supp:distance-benchmark}). Because $u$ is a distance percentile, $\eta$ is not a travel cost or distance decay coefficient. Both are event-specific response coefficients that can be positive or negative: the opportunity--distance model fits both with the uniform opportunity reference, the gravity and extended-radiation benchmark models fix $\eta=0$ and fit $\theta$, and distance-only fixes $\theta=0$ and fits $\eta$.

For each event, all four models fitted their free response coefficients by minimizing the mean squared error between the fitted and observed cumulative distributions across the 19 cutpoints, yielding fitted redistribution curves $\widehat T_{e,M}(u_k)$ by the same cumulative difference as in \cref{eq:tw} (full fitting and numerical details in Supplementary Section~\ref{supp:structural-construction}). To ensure a consistent comparison with empirical patterns, each model's dominant pattern $\Phi_M$ was extracted from its seven scaled fitted curves using the same SVD procedure as in Step 2 (without recentering or sign flipping). We evaluated all four models on two criteria (\cref{tab:benchmark}): squared pattern similarity with the observed 28-day dominant pattern, $E_M=\cos^2(\Phi_M,\phi_{28})$, and city-level cumulative distribution root-mean-square error (CDF RMSE), defined as the root-mean-square difference between fitted and observed curves across the 19 cutpoints (in percentage points) averaged equally across the seven events. The counts of calibrated parameters and response coefficients are reported in Supplementary Table~\ref{tab:candidates}.

To quantify device-sampling uncertainty in paired model differences, we generated 1,999 common device-cluster Poisson bootstrap draws while keeping all 49 baseline and 28 response dates fixed. Within each draw, each device received a random weight drawn from a Poisson(1) distribution, applied consistently across all dates and metropolitan domains. Using these weighted records, we rebuilt the baseline and post-event distributions, refitted the event coefficients and recomputed both the empirical and model dominant patterns. The 2.5th and 97.5th percentiles give 95\% intervals for device-sampling variability (Supplementary Section~\ref{supp:structural-construction}), comparing the opportunity--distance model against the single-coefficient ($\theta$-only) gravity and extended-radiation models and the distance-only benchmark (Supplementary Table~\ref{tab:classical-contrasts}).

To link these distance ranges to the earnings composition of job opportunities before turning to residents' actual visited neighborhoods in Step 4, we constructed job-earnings profiles from observed 2020 home--work commuting flows (\cref{fig:analytical-workflow}C). For the city of event $e$ and earnings category $s$, let $P_{e,s}(k)$ be the share of the category's flows (job counts) in distance bin $k$. Dividing by the uniform 5\% baseline bin share gives the relative density $h_{e,s}(k)=P_{e,s}(k)/0.05$, so a value of one denotes an equal share in every baseline distance-percentile bin. The longest-quartile share summed bins 16--20 ($u>0.75$); contrasts compared high- and low-earnings jobs.

\subsection{Step 4: Residential and visited socioeconomic contexts}

To test whether this shared distance pattern is accompanied by uniform or diverging shifts in visited socioeconomic contexts across residential income terciles, Step 4 built on the same eligible-visit rules and post-event week ($D+21$ to $D+27$) as Step 1, linking visits with pre-event VeraSet Home Location snapshots and ACS neighborhood incomes (\cref{fig:analytical-workflow}D). To track contextual change within the same population over time and address the UGCoP in a temporal setting \citep{kwan2012uncertain}, we followed a fixed residential-device panel: a balanced panel of devices, each assigned a unique pre-event home CBG inside the metropolitan domain, whose eligible non-home visits could occur inside or outside that domain. We refer to panel devices as residents. The panel spans three weekday-matched seven-day windows with 35-day spacing: the early baseline week ($D-49$ to $D-43$), the late baseline week ($D-14$ to $D-8$) and the post-event week ($D+21$ to $D+27$).

For each resident $j$, the residential socioeconomic context $X_j$ was the log median household income of the fixed home CBG, and the visited socioeconomic context $Y_{j,w}$ was the mean log neighborhood income across income-matched visits (visits to CBGs with a valid ACS income) on each observed day, averaged with equal day weights within window $w$. All retained residents then received equal weight. To ensure consistent measurement across windows, the primary panel required at least two observed days and at least 80\% income-matched eligible visits in every window.

Research on neighborhood effect averaging motivates examining the distribution of visited contexts \citep{kwan2018neap,cui2026sampling}. Because an overall mean cannot distinguish a common contextual shift from changes that differ across residential contexts, we jointly evaluated four panel summaries in each window (exact formulas in Supplementary Section~\ref{supp:context-analysis}): the mean visited socioeconomic context $\bar Y_w$ (converted back from the log scale to geometric-mean values for percentage comparisons), the residential--visited context slope $\beta_w$, the dispersion ratio $s_w$ measuring how widely visited contexts varied relative to residential contexts, and the mean absolute deviation from the panel's residential mean, $\delta_w$, scaled by residential standard deviation. Together, these indicators separate convergence from divergence: a flatter slope together with a smaller deviation indicates convergence toward the panel's residential mean, whereas a flatter slope with a larger deviation does not.

To control for pre-event temporal variation, we computed the difference-in-differences for each summary as the post-event change (post-event minus late baseline week) minus the preceding baseline change (late minus early baseline week) on the same panel. To ensure group definitions were not affected by post-event dropout, residential income terciles were defined by home-neighborhood median household income among devices observed in the late baseline week before imposing post-event retention. Uncertainty was estimated using 1,000 home-CBG cluster bootstrap replicates, with common cluster draws across windows and terciles. To assess sensitivity to data coverage, we repeated the analysis on a stricter three-day, 90\%-matching panel and a broader late-baseline/post-event paired panel. Overall, this panel analysis estimates the mean log income of visited neighborhoods, with equal weights for observed days and retained devices; device counts, data coverage, panel retention and panel sizes are reported for every event in Supplementary Table~\ref{tab:context-support}.

\FloatBarrier

\clearpage
\section{Results}

To distinguish recovery patterns shared across disasters from shifts specific to individual cities or residential groups, we trace how activity levels, trip distances and visited socioeconomic contexts changed across the seven events. In Detroit and Pensacola, activity levels remained within their normal ranges during the final post-event week, whereas trip distances shifted beyond theirs in opposite directions. Across all seven events, however, these contrasting responses shared a dominant redistribution pattern reproduced most closely by the opportunity--distance model, and job-earnings profiles linked longer baseline distances to higher-earnings opportunities. Yet this shared distance pattern did not imply uniform contextual change: within fixed residential-device panels, visited socioeconomic contexts diverged across events and residential income terciles in ways that panel means alone can obscure.

\subsection{Trip distances change while activity levels remain within the normal range}

\begin{figure}[!htb]
\centering
\includegraphics[width=\textwidth]{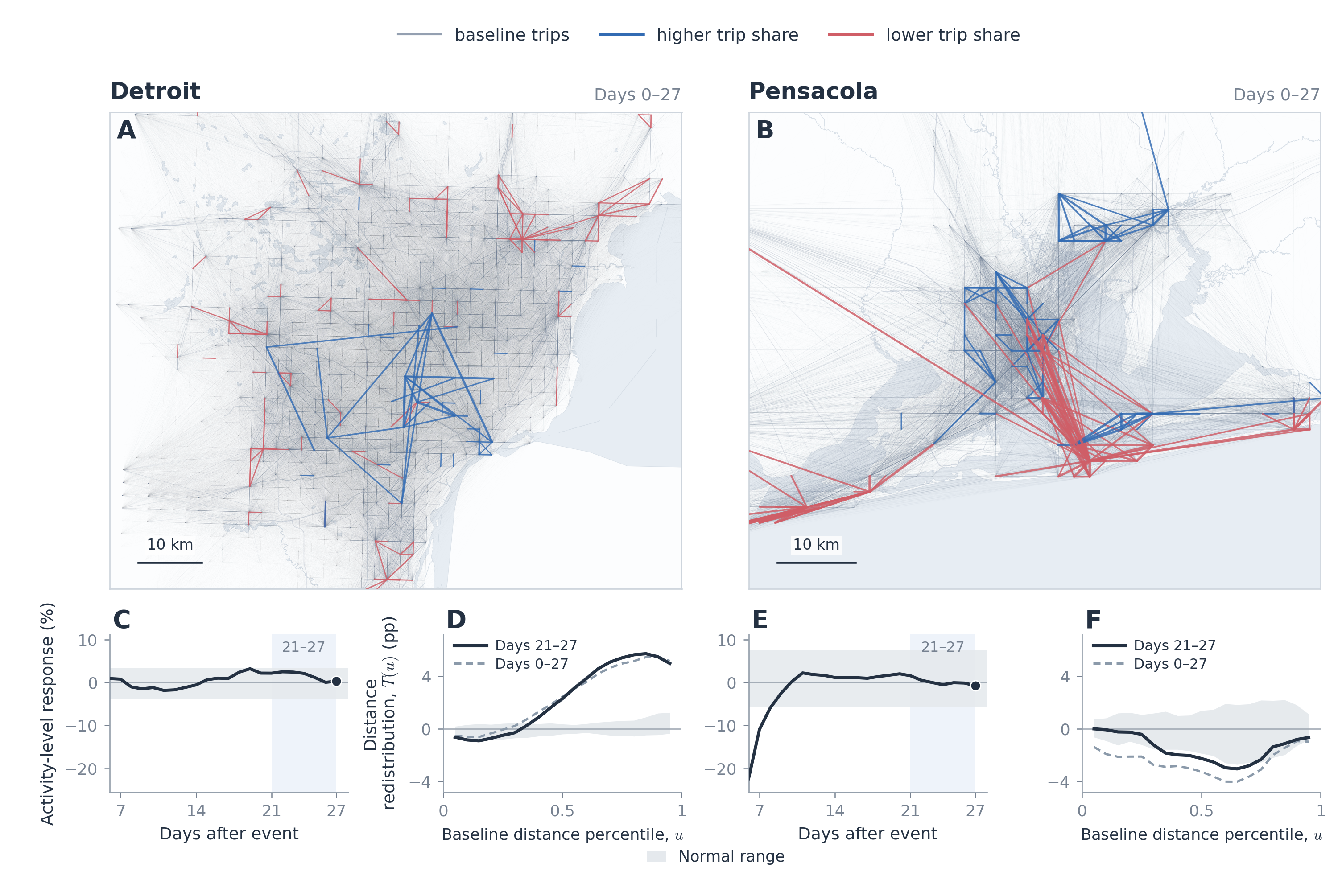}
\caption{\textbf{Activity level and distance redistribution in Detroit and Pensacola:} (A,~B) Spatial changes in trip shares over days 0--27; widths of the colored lines indicate absolute share changes. (C,~E) Rolling seven-day responses in activity level. (D,~F) Distance redistribution curves for days 21--27 (solid) and 0--27 (dashed). Gray bands show normal ranges across baseline seven-day windows (minimum--maximum), evaluated at each distance cutpoint for the distance redistribution curves.}
\label{fig:quantity-space}
\end{figure}

To test whether activity levels within the normal range imply unchanged spatial mobility, we first compared activity levels and trip distances during the same final post-event week (days 21--27) in two contrasting disasters: Metro Detroit (after the June 2021 flood) and Pensacola (after Hurricane Sally in September 2020). During that week, activity levels remained within their normal ranges in both cities, averaging $+0.30\%$ in Detroit and $-0.74\%$ in Pensacola (Figures~\ref{fig:quantity-space}C and~\ref{fig:quantity-space}E). Across all evaluated post-event seven-day rolling windows (ending on days 6--27), Detroit's activity level remained within its normal range, whereas Pensacola's returned to its normal range after its first three rolling seven-day means fell below it (Supplementary Section~\ref{supp:time-comparison}).

Over the same week, however, trip-distance distributions in both cities shifted beyond their normal ranges in opposite directions (Figures~\ref{fig:quantity-space}D and~\ref{fig:quantity-space}F). The distance redistribution curve reached a maximum of $+5.73$ percentage points in Detroit, indicating a shift toward longer trips, and a minimum of $-3.03$ percentage points in Pensacola, indicating a shift toward shorter trips; both curves extended outside their normal ranges across parts of the baseline distance-percentile scale. Mapped over days 0--27, the largest grid-pair share changes visually reflected these opposite shifts, with gains among longer trips across Detroit and declines among longer trips alongside gains among shorter trips in Pensacola (Figures~\ref{fig:quantity-space}A and~\ref{fig:quantity-space}B). Activity levels within the normal range therefore coexisted with altered trip-distance distributions during the same post-event week (Supplementary Section~\ref{supp:quantity-spatial}).

\subsection{A dominant redistribution pattern with event-specific departures}

\begin{figure}[!htbp]
\centering
\includegraphics[width=\textwidth]{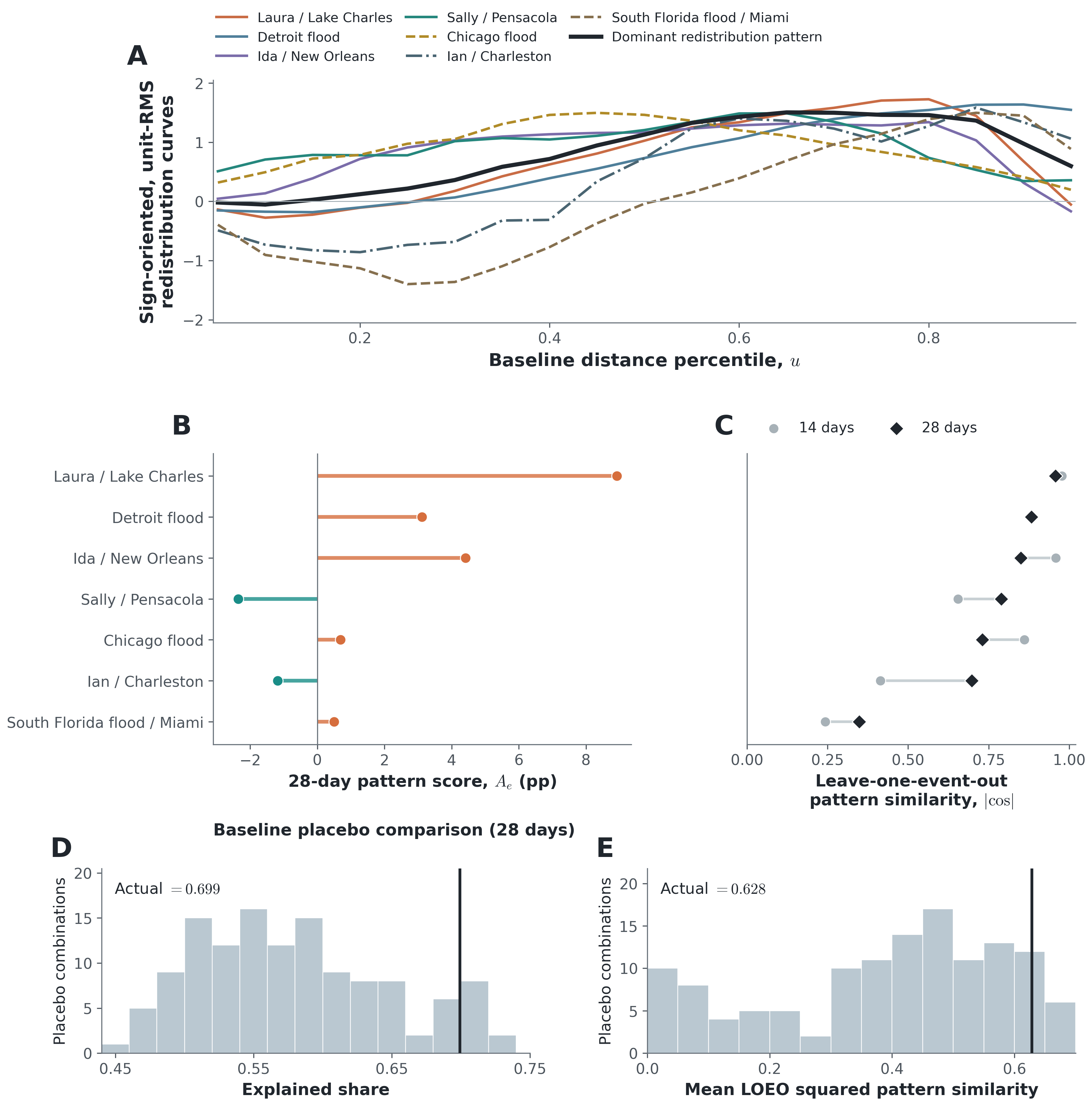}
\caption{\textbf{Dominant redistribution pattern and cross-event pattern similarity:} (A) Scaled 28-day event curves (oriented to the same sign) and the dominant pattern. (B) 28-day pattern scores. (C) Leave-one-event-out (LOEO) pattern similarity at 14 and 28 days. (D,~E) Matched baseline placebo comparisons of explained share and mean LOEO squared pattern similarity. Histograms show placebo combinations; vertical lines mark the actual event combination. Panels D and E use matched seven-day references; A--C use the primary baseline reference.}
\label{fig:mode}
\end{figure}

Because Detroit and Pensacola shifted in opposite directions, we next asked whether trip-distance responses across all seven disasters were purely event-specific or shared a common redistribution shape once direction and size were separated on the baseline distance-percentile scale. Joint estimation across all seven events revealed a dominant redistribution pattern (\cref{fig:mode}A; Supplementary Table~\ref{tab:seven-mode}) that rose gently over shorter distances and peaked in the upper percentiles, showing that redistribution concentrated among longer baseline trips rather than spreading evenly over all distances. It captured 66.6\% of the scaled 14-day curves and 70.7\% of the scaled 28-day curves, while the second mode accounted for 28.0\% and 26.4\%, respectively.

Sharing a common redistribution shape, however, does not mean that disasters shift travel in the same direction or by the same magnitude. Examining the event-specific pattern scores $A_e$ confirmed that this shared pattern coexisted with opposite directions and varying sizes of redistribution across events (\cref{fig:mode}B): along the 28-day dominant pattern, scores were positive for five events and negative for two, indicating shifts toward longer and shorter trips, respectively, with a median absolute score of 2.35 percentage points.

Because a dominant pattern estimated jointly from seven events could still overfit the cohort, we tested whether the shape generalized to held-out disasters via leave-one-event-out evaluation (\cref{fig:mode}C). When each event curve was compared with a pattern estimated from the remaining six events, mean LOEO pattern similarity reached 0.713 at 14 days and 0.751 at 28 days, confirming out-of-sample generalization while also highlighting an event-specific departure. At 28 days, six of the seven events achieved similarities between 0.698 and 0.957, whereas the South Florida flood departed from the common shape with a similarity of 0.348.

Because trip-distance distributions fluctuate across weeks even without a disaster, cross-event consistency must be benchmarked against baseline mobility variability. Relative to matched baseline placebos, post-event responses were more consistent across cities (Figures~\ref{fig:mode}D and~\ref{fig:mode}E): under matched seven-day references, the 28-day explained share was 69.9\% (compared with 70.7\% under the primary baseline reference), exceeding the baseline placebo median of 56.8\% by 13.1 percentage points. Mean LOEO squared pattern similarity reached 0.628, above the placebo median of 0.435. The 14-day comparisons followed the same ordering relative to their placebo medians (Supplementary Table~\ref{tab:ordinary-calibration}). Across both windows, these results place the post-event response toward the upper end of the matched placebo distributions, providing descriptive support for a dominant pattern across disasters.

\FloatBarrier

\subsection{Geographic references and a distance shift describe the dominant pattern}

\begin{figure}[!htbp]
\centering
\includegraphics[width=0.80\textwidth]{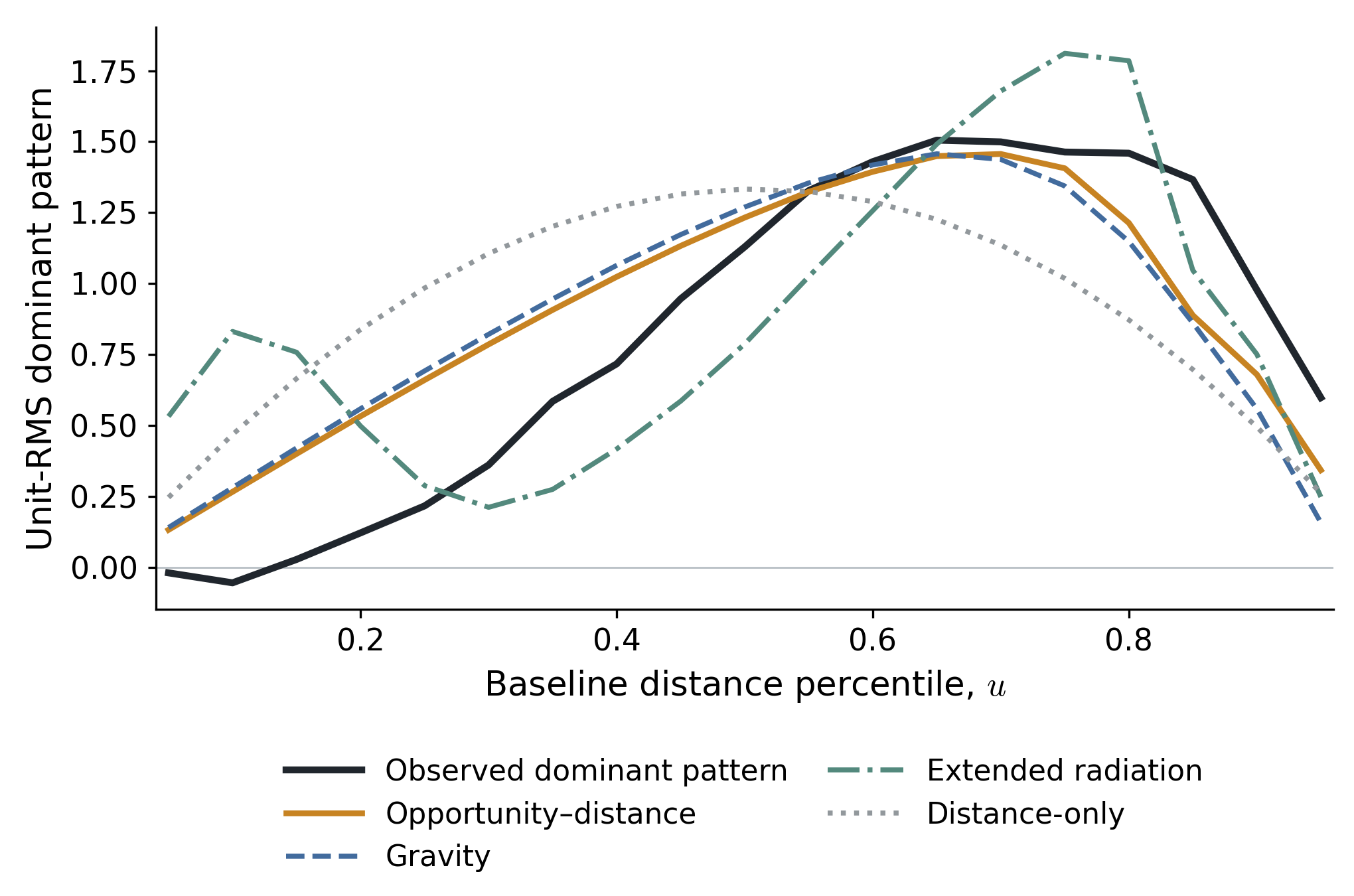}
\caption{\textbf{Observed and modeled dominant redistribution patterns for the seven-event 28-day comparison.}}
\label{fig:opportunity}
\end{figure}

To test what geographic structure accounts for this concentration of redistribution in the upper distance percentiles, we compared four candidate response models against the 28-day observations (\cref{fig:opportunity,tab:benchmark}). The opportunity--distance model, which combines the uniform opportunity reference with an event-specific distance shift, reproduced both the 28-day dominant pattern and individual city responses across all seven events more closely than any benchmark. It achieved the highest squared pattern similarity ($E_M=0.9223$, compared with 0.7616--0.8983 for the benchmarks) and the lowest mean city-level error (CDF RMSE: 1.0180 percentage points, compared with 1.5081--1.6827 percentage points). Visually, the observed dominant pattern peaked in the upper half of the baseline distance-percentile scale rather than symmetrically around the median (\cref{fig:opportunity}): the distance-only model missed this asymmetry, extended radiation deviated at both short and long distances, and only the opportunity--distance and gravity models tracked the right-shifted peak closely.

Although opportunity--distance fitted two event response coefficients rather than one, its uniform opportunity reference required no city-level calibration, whereas gravity required three calibrated parameters per city and extended radiation required one. To test whether its performance advantages exceeded device-sampling uncertainty, we evaluated paired model contrasts in a device-cluster bootstrap, where opportunity--distance consistently achieved lower city-level error than all three benchmarks, with all 95\% intervals for paired CDF RMSE differences below zero. It also outperformed distance-only and extended radiation in squared pattern similarity (95\% intervals for paired differences above zero), while remaining comparable to gravity (Supplementary Tables~\ref{tab:classical-city-errors} and \ref{tab:classical-contrasts}).

\begin{table}[htbp]
\centering
\caption{Performance of the four geographic response models for the seven-event 28-day response.}
\label{tab:benchmark}
\small
\renewcommand{\arraystretch}{1.15}
\begin{tabularx}{\textwidth}{Y r r}
\toprule
Model & \shortstack{Squared pattern\\similarity $E_M$ $\uparrow$} & \shortstack{Mean CDF RMSE\\(percentage points) $\downarrow$} \\
\midrule
Distance-only & 0.7616 & 1.6827 \\
Gravity & 0.8983 & 1.5081 \\
Extended radiation & 0.8543 & 1.6740 \\
Opportunity--distance & \textbf{0.9223} & \textbf{1.0180} \\
\bottomrule
\end{tabularx}
\par\vspace{0.4em}
\begin{minipage}{\textwidth}
\footnotesize\setstretch{1.05}
Squared pattern similarity is the squared cosine between observed and fitted dominant patterns. CDF RMSE is averaged equally across the seven events. Arrows indicate the preferred direction; bold values identify the best point estimate in each column. Opportunity--distance fits two response coefficients per event with an uncalibrated reference; each benchmark model fits one. Model calibration is specified in Supplementary Table~\ref{tab:candidates}.
\end{minipage}
\end{table}

\FloatBarrier

Because trip distances alone do not show the socioeconomic attributes of the opportunities at each distance, we next examined job-earnings profiles on the same baseline distance-percentile scale. Across all three earnings categories, home--work commuting flows were concentrated toward the longer end of each city's baseline trip-distance distribution (\cref{fig:wage}A). In six of the seven cities, high-earnings job flows held larger shares in the longest baseline distance quartile than low-earnings job flows, with high-minus-low differences ranging from $+6.01$ to $+6.90$ percentage points; only Charleston reversed this ordering, at $-1.37$ percentage points (\cref{fig:wage}B). These contrasts link post-event shifts toward shorter or longer trips to the earnings composition of commuting job opportunities in the corresponding distance ranges.

\begingroup
\setlength{\intextsep}{4pt}
\begin{figure}[!htbp]
\captionsetup{skip=4pt}
\centering
\includegraphics[width=\textwidth]{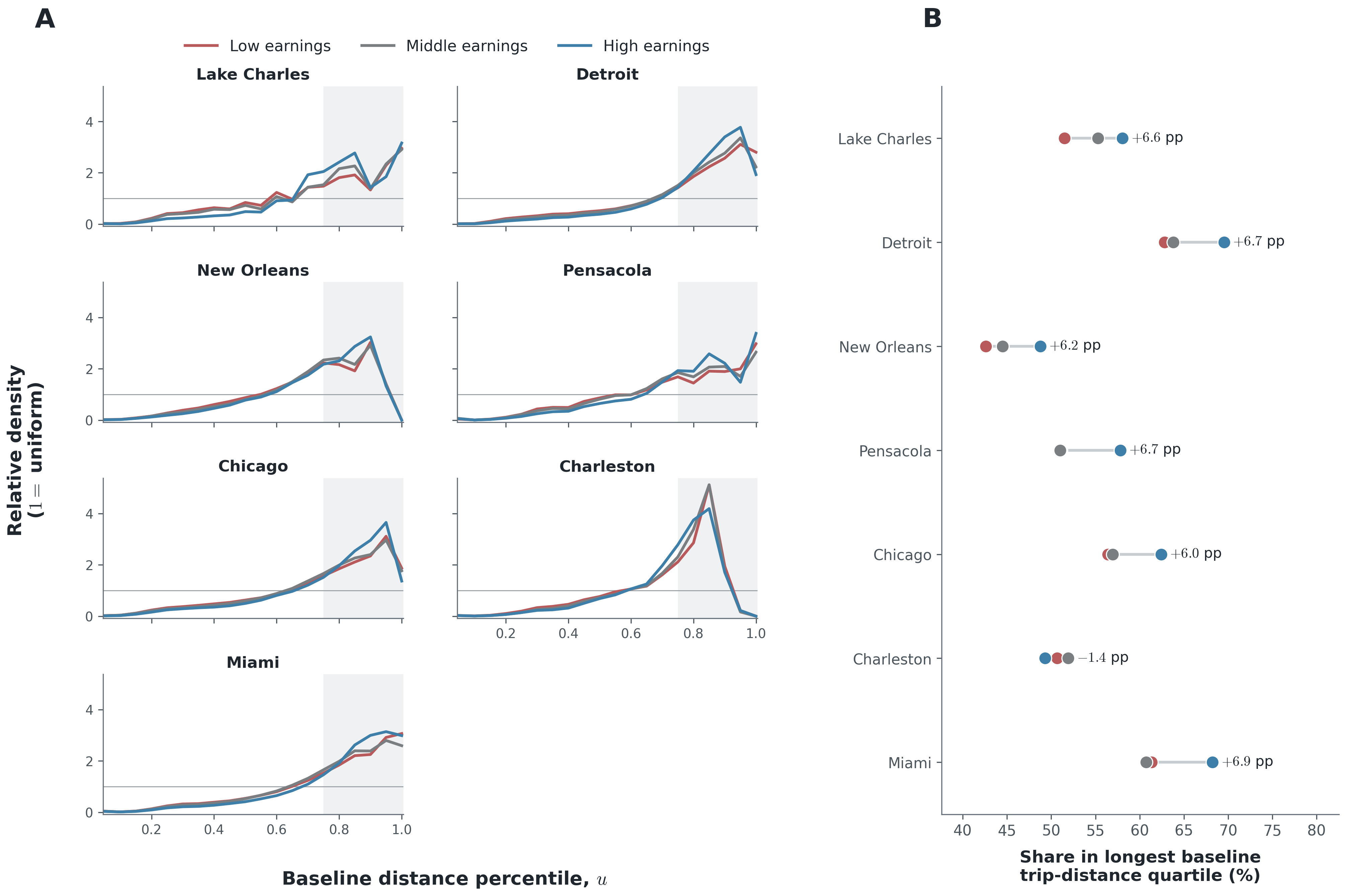}
\caption{\textbf{Job-earnings profiles across baseline distance-percentile bins:} (A) Relative densities of home--work commuting flows by job-earnings category. Shading marks the longest quartile of baseline trip distances. (B) Shares of each category's flows in that quartile. Labels show high-minus-low differences in percentage points.}
\label{fig:wage}
\end{figure}
\endgroup

\FloatBarrier

\subsection{Visited socioeconomic contexts change differently across residential income terciles}

\begin{figure}[!htbp]
\centering
\includegraphics[width=\textwidth]{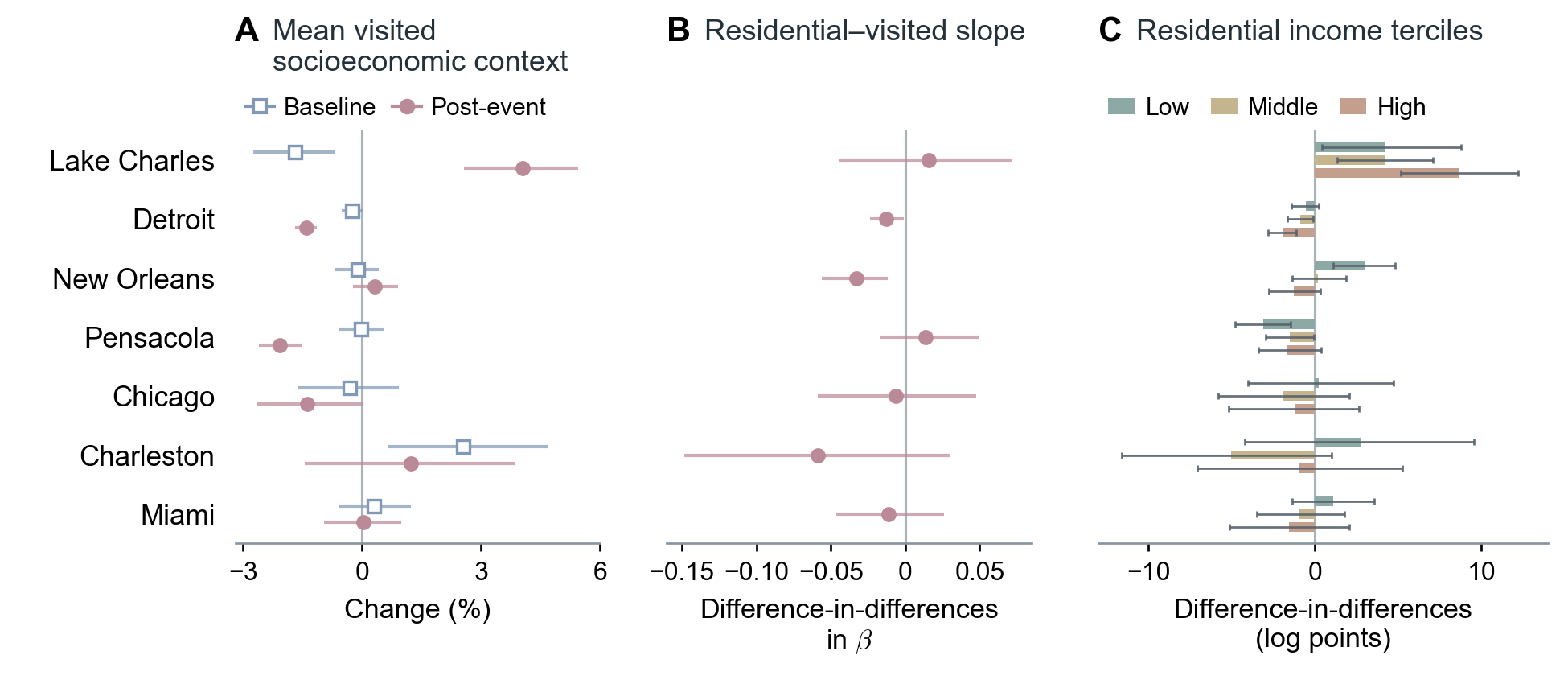}
\caption{\textbf{Changes in visited socioeconomic contexts within fixed residential-device panels:} (A) Baseline and post-event changes in geometric-mean visited socioeconomic context. (B) Difference-in-differences in the residential--visited context slope, $\beta$. (C) Difference-in-differences in mean visited socioeconomic context by residential income tercile. Difference-in-differences subtracts the preceding baseline change from the post-event change. Error bars show 95\% cluster-bootstrap intervals (clustered by home CBG). One log point equals 0.01 log unit.}
\label{fig:context}
\end{figure}

Because distance redistribution and city-level job-earnings profiles cannot reveal which neighborhoods residents actually visit, we next tracked visited socioeconomic contexts within fixed residential-device panels (\cref{fig:context}A). In the same post-event weeks examined for activity levels and trip distances, geometric-mean visited socioeconomic context fell by 1.4\% in Detroit (95\% cluster-bootstrap interval: $-1.7$ to $-1.1$\%) and by 2.1\% in Pensacola ($-2.6$ to $-1.5$\%) relative to the late baseline week, with both declines exceeding the preceding baseline changes. Activity levels within the normal range therefore coexisted with shifts toward neighborhoods with lower historical household incomes, even though trip distances moved in opposite directions in the two cities. Across the remaining five events, the geometric mean rose by 4.1\% in Lake Charles (95\% interval: 2.6 to 5.4\%), while 95\% intervals spanned zero in the other four events.

A shift in the panel mean does not necessarily alter how visited contexts vary across residents, because a uniform shift across the panel leaves the residential--visited context slope unchanged (\cref{fig:context}B). Difference-in-differences point estimates indicated a flatter residential--visited context slope in five of the seven events, with 95\% intervals excluding zero in Detroit ($-0.0129$) and New Orleans ($-0.0330$). Notably, New Orleans exhibited this clear slope flattening even though its mean visited socioeconomic context changed little, pointing to offsetting shifts across residential groups.

To identify which residential groups drove these slope shifts, particularly where panel means masked contrasting movements, we next compared residential income terciles directly (\cref{fig:context}C; Supplementary Table~\ref{tab:context-group-intervals}). In New Orleans, the panel mean changed little, yet the low-income tercile shifted toward higher-income visited neighborhoods; alongside the flatter slope, the high-minus-low difference-in-differences reached $-4.32$ log points (one log point is approximately 1\%; 95\% interval: $-6.70$ to $-1.87$). In Detroit, by contrast, visited socioeconomic context declined more sharply for the high-income tercile ($-1.94$ log points) than for the low-income tercile ($-0.56$ log points), yielding a high-minus-low contrast of $-1.38$ log points ($-2.61$ to $-0.21$). Both tercile contrasts, together with the mean declines in Detroit and Pensacola, persisted under the stricter criteria for data coverage (Supplementary Section~\ref{supp:context-analysis}).

Because a flatter residential--visited context slope can reflect either convergence toward the panel's residential mean or asymmetric departure from it, we evaluated the dispersion ratio and mean absolute deviation alongside the slope (Supplementary Tables~\ref{tab:context-contrasts} and \ref{tab:context-levels}). Together, these measures showed that a flatter slope did not mark the same distributional shift in Detroit and New Orleans. In the late baseline week, visited socioeconomic contexts were already less dispersed than residential contexts across all seven events, with dispersion ratios ranging from 0.64 to 0.94. In the primary panel, difference-in-differences estimates showed that Detroit paired its flatter slope with a larger mean absolute deviation from the panel's residential mean ($+0.0092$; 95\% interval: 0.0013 to 0.0164), while its interval for the dispersion ratio spanned zero. In New Orleans, by contrast, the slope, the dispersion ratio ($-0.0277$; 95\% interval: $-0.0485$ to $-0.0067$) and the mean absolute deviation ($-0.0198$; $-0.0345$ to $-0.0061$) all decreased beyond the preceding baseline change. Thus, a flatter slope marked convergence toward a narrower distribution closer to the panel's residential mean in New Orleans, whereas in Detroit it accompanied a larger deviation from that mean.

\FloatBarrier

\section{Discussion}

Returning to the normal range of activity levels is not sufficient evidence that the geography supporting everyday functions has been restored. Because resumed activity can rely on different trip distances and destinations, distance redistribution may reflect post-disaster adaptation \citep{meerow2016defining}. The direction of that shift is a diagnostic signal rather than an outcome in itself: longer trips may sustain access through more distant substitutes, whereas shorter trips may indicate either reliance on nearby opportunities or restricted access to farther destinations. Whether either shift supports recovery ultimately depends on whether residents can still meet everyday needs.

Across disasters, the dominant redistribution pattern captures similarity in how trip shares change across distance percentiles even when individual events shift in opposite directions or by different amounts. Notably, the opportunity--distance model reproduces this pattern without city-level calibration, achieving lower city-level error than gravity and extended radiation calibrated to pre-event commuting while matching gravity's pattern similarity \citep{simini2012universal,lenormand2016systematic}. This result suggests that post-disaster distance redistribution is shaped jointly by the spatial layout of urban opportunities and a citywide shift in travel constraints, rather than by fixed pre-event distance decay. These findings complement network studies of disruption propagation and business recovery \citep{yabe2025behaviour,liu2025business} and metropolitan analyses of mobility correlation decay \citep{li2026spatialreach} by isolating how everyday trips redistribute across distance ranges.

Socioeconomic shifts during recovery cannot be inferred from trip distances alone. Detroit and Pensacola both shifted toward neighborhoods with lower historical household incomes even though their trip distances moved in opposite directions. By following the same residents at fixed home neighborhoods, our panel design extends the UGCoP to a temporal comparison of disaster recovery \citep{kwan2012uncertain}: when post-event mobility alters where people go, everyday socioeconomic exposure can change without residential relocation or drops in activity level.

Disaggregating panel outcomes across residential income terciles further extends neighborhood effect averaging into post-disaster recovery. The NEAP literature highlights how daily mobility attenuates residential contrasts, with outcomes shaped by both mobility patterns and socio-spatial structure \citep{kwan2018neap,cui2026sampling}. Our comparison of Detroit and New Orleans shows that a flatter residential--visited context slope does not automatically signify convergence: whereas New Orleans narrowed toward the panel's residential mean, Detroit's flatter slope accompanied greater departure from it. Recovery assessments must therefore interpret slope changes alongside whether visited contexts become more concentrated around, or move away from, the residential mean.

Treating recovery in activity level as one component rather than an endpoint gives this framework a practical diagnostic role. Where activity levels, trip distances and visited contexts across residential income terciles diverge, recovery managers can target follow-up assessments of destination availability, transport disruption and equitable service access. Operationally, these diagnostics map directly onto two U.S. planning frameworks. Under the Federal Emergency Management Agency's (FEMA) National Disaster Recovery Framework (NDRF), coordinators could pair these three indicators to locate access barriers across the Infrastructure Systems, Economic and Community Assistance recovery support functions \citep{fema2024ndrf}. Under the U.S. Department of Transportation's PROTECT (Promoting Resilient Operations for Transformative, Efficient, and Cost-Saving Transportation) program, comparing post-event trip-distance changes against each city's residence--workplace reference could help state departments of transportation and metropolitan planning organizations prioritize vulnerable corridors or service areas within Resilience Improvement Plans \citep{fhwa2022protect}.

Several boundaries qualify these findings. Testing independent disasters and longer post-event windows will be needed to establish how consistently the dominant redistribution pattern holds across hazard types, urban forms and recovery stages. In addition, mobile location panels raise representativeness concerns when informing disaster decisions \citep{li2026unbox}; we therefore document panel sizes and retention across every window, noting lower retention in Chicago (9.1\%), Charleston (21.9\%) and Miami (40.2\%) compared with 72.6--78.1\% in the other four cities (Supplementary Table~\ref{tab:context-support}) and interpret citywide trip distributions jointly with fixed-panel contextual shifts within the same week. Connecting these spatial diagnostics to functional recovery also requires complementary evidence on activity purposes, local service availability, additional neighborhood attributes and residents' experiences of whether everyday needs are met.

Beyond acute weather disasters, the comparative design offers broad transferability because it anchors each city to its own baseline distance percentiles and fixed residential-device panels. The same framework can be adapted to monitor gradual urban pressures, including energy shortages, phased infrastructure transitions and shifts in transport or land use policy. Extending this approach beyond auto-oriented U.S. cities, particularly to dense, transit-oriented Asian metropolitan areas, will also clarify how urban form and multimodal accessibility mediate both distance redistribution and visited socioeconomic contexts.

\section{Conclusion}

This study extends activity-based disaster recovery assessment by distinguishing recovery in activity level from changes in trip distances and visited socioeconomic contexts. Across seven U.S. flood and hurricane events, standardized baseline distance percentiles reveal a dominant redistribution pattern that the opportunity--distance model reproduces most closely from residence--workplace geography and an event-specific distance shift. Alongside this shared spatial pattern, fixed residential-device panels show that visited socioeconomic contexts change differently across cities and residential income terciles, uncovering disparities that panel means alone conceal.

Together, these findings demonstrate that a shared pattern of trip-distance change does not imply uniform recovery contexts: activity levels within the normal range can coexist with altered trip distances and visited contexts, and a flatter residential--visited context slope can signal divergence as well as convergence. Recovery monitoring should therefore ask not only how much activity has returned, but how trip distances and visited contexts have shifted and which residential groups warrant closer attention. Framed this way, the approach supports operational recovery and resilience planning while offering a transferable diagnostic for acute disasters and gradual urban transitions alike.

\section*{Acknowledgments}

This research was supported by grants from the Hong Kong Research Grants Council (General Research Fund Grant nos.\ 14605920, 14606922, 14603724; Collaborative Research Fund Grant no.\ C4023-20GF; Research Matching Grants RMG 8601219, 601242, 3110151); a grant from the Research Committee on Research Sustainability of Major Research Grants Council Funding Schemes (3133235) of the Chinese University of Hong Kong (CUHK); a grant from the 1+1+1 CUHK-CUHK(SZ)-GDSTC Joint Collaboration Fund (4760974); a grant from the Vice-Chancellor\textquoteright s One-off Discretionary Fund (Smart and Sustainable Cities: City of Commons) (4930787) of CUHK; the Start-Up Grant (SUG) project ``Geospatial Artificial Intelligence for Climate Resilient Urban Environment'' from the National University of Singapore (E-109-00-0036-01); and the project ``Assessing Urban Flood Resilience against Climate Extreme with GeoAI in Southeast Asia,'' funded by the Singapore Ministry of Education Academic Research Fund Tier 1 (A-8004907-00-00).

\section*{ORCID}

Zhihang Liu (\href{mailto:zhihangliu@link.cuhk.edu.hk}{\nolinkurl{zhihangliu@link.cuhk.edu.hk}}): 0009-0000-6281-418X\\
Mei-Po Kwan (\href{mailto:mpk654@gmail.com}{\nolinkurl{mpk654@gmail.com}}): 0000-0001-8602-9258\\
Jinlin Wu (\href{mailto:jwu923@connect.hkust-gz.edu.cn}{\nolinkurl{jwu923@connect.hkust-gz.edu.cn}}): 0009-0009-3279-5374\\
Winston Yap (\href{mailto:winyap@cornell.edu}{\nolinkurl{winyap@cornell.edu}}): 0000-0002-7736-3024\\
Hao Li (\href{mailto:hao.li@nus.edu.sg}{\nolinkurl{hao.li@nus.edu.sg}}): 0000-0002-6336-8772

\section*{Data and code availability}

VeraSet Visits and Home Location data were produced by VeraSet and accessed through Dewey Data Inc. \citep{veraset_visits_dewey,veraset_home_documentation}. The study windows and Home Location snapshot months are specified in Supplementary Sections~\ref{supp:study-design} and~\ref{supp:context-analysis}. The commercial licenses restrict redistribution. LODES and ACS are public U.S. Census Bureau data \citep{uscensus_lodes84,uscensus_lodes8_data,uscensus_acs2019_income}. Core analysis code, study design metadata and synthetic examples are available for anonymous peer review at \url{https://anonymous.4open.science/r/recovery-in-motion-ED67/}. The repository does not include empirical mobility records or empirical aggregate input tables. Aggregate results will be deposited upon publication, subject to the mobility data license and disclosure review. Contextual profiles of individual devices remain restricted.

\section*{Declaration of generative AI use}

During manuscript preparation, the authors used GPT-4.5 (OpenAI) to improve English-language clarity and readability.

\begingroup
\raggedright

\endgroup

\end{document}


\section*{Supplementary information}
\noindent\textit{A dominant pattern of trip-distance redistribution during urban disaster recovery}
\vspace{0.6em}

\setcounter{subsection}{0}
\setcounter{secnumdepth}{3}
\renewcommand{\thesubsection}{S\arabic{subsection}}
\renewcommand{\theHsubsection}{supp.\arabic{subsection}}
\renewcommand{\theHsubsubsection}{\theHsubsection.\arabic{subsubsection}}

These notes supplement the four-step Data and methods workflow in the main text. Supplementary Sections~\ref{supp:study-design}--\ref{supp:quantity-spatial} define the study scope, document the activity and trip measurements, and specify the two-city comparison. Sections~\ref{supp:mode-details} and~\ref{supp:structure-earnings} detail the dominant-pattern estimation, baseline placebo comparison, geographic response models and job-earnings analyses. Section~\ref{supp:context-analysis} specifies the analysis of residential and visited socioeconomic contexts.

\subsection{Study design and event scope}
\label{supp:study-design}

The cohort contains seven events, each in a different metropolitan area: Hurricane Laura/Lake Charles (2020), Hurricane Sally/Pensacola (2020), the Detroit flood (2021), Hurricane Ida/New Orleans (2021), Hurricane Ian/Charleston (2022), the Chicago flood (2023) and the South Florida urban flood/Miami (2024). Supplementary Table~\ref{tab:study-domains} lists the local event dates, metropolitan domains and documented event settings; Supplementary Table~\ref{tab:events} reports the 28-day response summaries.

For each event, common event-relative windows aligned the activity observations in time. With local event date $D$, the baseline period comprised $D-56$ through $D-8$ (49 days), followed by a seven-day transition buffer from $D-7$ through $D-1$. Responses were summarized over the first 14 and 28 post-event days, $D$ through $D+13$ and $D$ through $D+27$. The estimates therefore used 49 baseline dates and 28 post-event dates per event. Each metropolitan domain was defined by a fixed set of central metropolitan counties before the distance redistribution curves were inspected. Each local event date lies within the documented event episode.

\subsection{Step 1 measurement details}
\label{supp:measurement-details}

Step 1 measures activity levels from visit counts and trip-distance distributions from weighted inter-destination trips. Both measurements begin with the record-selection rules below.

\subsubsection{Record eligibility and trip selection}
\label{supp:record-selection}

For each event, VeraSet visits were assigned to dates using the provider's encoded local clock, without an additional timezone shift. All provider parts for the calendar date before, on and after each target local date were read to recover complete local device-day sequences. Eligible records required nonmissing device and place identifiers, a non-home location, and a dwell time from 10 to 600 minutes. Records sharing device identifier, UTC timestamp, and place identifier were deduplicated across the combined source parts. These eligible visits supplied the city activity counts and complete recorded device-day sequences.

For each device observed at least once inside a metropolitan domain on a local date, all eligible visits on that device-day were ordered before trips were selected. Retained trips joined consecutive visits in this filtered eligible non-home sequence to distinct place identifiers no more than six hours apart, with at least one endpoint inside the metropolitan domain; excluded home-labeled or out-of-range dwell records were filtered out prior to sequencing and did not act as sequence breaks. Both endpoint timestamps had to be unique within the device-day sequence, and both endpoints required valid coordinates.

\subsubsection{Activity-level normalization}
\label{supp:quantity-normalization}

To account for changes in overall panel size, eligible city visits were normalized by the corresponding national count. On date $t$, the activity level in metropolitan domain $i$ was
\begin{equation}
q_i(t)=10^6\frac{V_i(t)}{N(t)},
\end{equation}
where $V_i(t)$ and $N(t)$ are the city and national visit counts after the same eligibility and deduplication rules. Thus, $q_i(t)$ is the number of eligible city visits per million eligible national visits. Step 1 compares $q_i(t)$ with its weekday-matched baseline reference to obtain the activity-level response $R_i(t)$.

\subsubsection{Distance redistribution curve and Wasserstein distance}
\label{supp:distance-response}

The trip-distance distribution is measured from the weighted inter-destination trip distances in Step 1. On the baseline distance-percentile scale $u$, changes in this distribution are summarized by the distance redistribution curve $T_{i,w}(u)$, as defined in \cref{eq:u,eq:tw}. The 19 distance cutpoints were derived from each metropolitan domain's 49-day baseline distribution and held fixed across response windows. Specifically, the 19 cutpoints were obtained by normalizing each baseline date's weighted trip-distance distribution to sum to one and averaging with equal weight across the 49 baseline dates. To form the weekday-matched baseline reference used identically in both Step 1 and Step 3, let $m_i(t,k)$ denote the equal-device-day weighted trip mass in distance bin $k\in\{1,\ldots,20\}$ on date $t$, and let $N(t)$ be the nationwide eligible visit denominator. Each baseline date's bin mass was scaled by $N(t)$ as $r_i(t,k)=10^6 m_i(t,k)/N(t)$, summarized by its weekday median $\tilde b_i(w,k)=\operatorname{median}_{t\in\mathcal B_w} r_i(t,k)$ across the seven baseline dates sharing weekday $w$, and normalized to unit mass:
\begin{equation*}
b_i(w,k)=\frac{\tilde b_i(w,k)}{\sum_{h=1}^{20}\tilde b_i(w,h)},\qquad
F^{\mathrm{base}}_{i,w}\{d_i(u_k)\}=\sum_{h=1}^{k} b_i(w,h).
\end{equation*}
On each observed date $t$, scaling by $N(t)$ cancels upon daily normalization to unit mass, giving $p^{\mathrm{obs}}_i(t,k)=m_i(t,k)/\sum_{h=1}^{20}m_i(t,h)$. Averaging $b_i(w_t,k)$ across the 28 response dates yields the Step 3 baseline reference $b_e(k)$, ensuring exact equivalence between Step 1's empirical curve and Step 3's target. These cutpoints also defined the distance bins for the LODES comparisons in Supplementary Section~\ref{supp:structure-earnings}.

The relation to Wasserstein distance clarifies why the main analysis retains the full signed response curve. The area $\int_0^1|T_{i,w}(u)|\,du$ is the one-dimensional Wasserstein-1 distance between the window-mean observed and baseline distributions in the percentile metric \citep{vallender1974calculation}. The full signed curve preserves response direction and locates the cutpoints carrying redistribution. It measures aggregate redistribution of recorded trip mass across distance cutpoints.

\subsection{Same-week comparison and geographic displays}
\label{supp:quantity-spatial}

This section documents the comparison of activity levels and trip-distance distributions in \cref{fig:quantity-space}, including the measurement windows, normal ranges and geographic displays.

\subsubsection{Same-week comparison of activity level and trip distances}
\label{supp:time-comparison}

The same-week comparison of activity level and trip distances used days 21--27, the last complete week of the 28-day response window, for both measurements. This window was fixed before its distance redistribution curve was calculated.

For the activity level, the trajectories in \cref{fig:quantity-space}C,E are arithmetic means of $R_i(t)$ over trailing seven-day windows containing only post-event dates, with endpoints from day 6 through day 27. We denote this trailing mean by $R_i^{(7)}(t)$, so the activity-level response for days 21--27 was $R_i^{(7)}(27)$.

For the trip-distance distribution, the distance redistribution curve was calculated over the same seven dates using \cref{eq:tw}, giving the solid curves in \cref{fig:quantity-space}D,F. The days-0--27 curves were retained as dashed references.

Normal ranges for both measurements were calculated from the 43 complete seven-day windows in the baseline period. Applying the trailing seven-day mean to these windows defined the normal range of the activity level. Applying the same daily normalization and seven-day redistribution calculation yielded the pointwise minima and maxima around the distance redistribution curves. These normal ranges are empirical minimum--maximum summaries of baseline variation.

Across the displayed activity-level rolling windows, the Detroit trajectory remained within its normal range throughout, and only the first three Pensacola endpoints fell below the normal range.

\subsubsection{Geographic display construction}
\label{supp:geographic-display}

The geographic maps in \cref{fig:quantity-space}A,B display changes over days 0--27; the same-week comparison of activity level with trip distances uses days 21--27. For these maps, reciprocal trips were combined on a fixed 2-km display grid, with baseline and post-event mass normalized separately. Colored-line width increases with the absolute change in normalized trip share on a common scale across the two maps.

Map support was restricted to the central-county bounding frame with a 7.5\% margin and to grid-cell pairs no longer than the 95th distance percentile of baseline trips between distinct grid cells. We retained 900 grid-cell pairs ranked by the mean of their baseline and post-event shares and highlighted the 180 largest absolute share changes. All baseline grid-cell pairs within display support formed the faint background.

The rectangular map viewports followed the central 95\% envelope of endpoint coordinates weighted by baseline trip mass, with a 2\% margin and a common 1.20:1 aspect ratio. Lines crossing a viewport boundary were clipped. Census TIGER/Line roads and water and Natural Earth land and lakes provided geographic context. Viewport and line-selection rules were applied after estimation for visualization; numerical analyses used the complete eligible set of trips.

\subsection{Estimation and diagnostics of the dominant redistribution pattern}
\label{supp:mode-details}

Step 2 takes the distance redistribution curves from Step 1 as its inputs. Each event has one metropolitan domain in the cohort, so the corresponding indices $e$ and $i$ satisfy
\begin{equation}
T_{e,w}(u)=T_{i,w}(u).
\end{equation}
Each event retains its own baseline reference distribution and event-relative windows, as specified in Supplementary Sections~\ref{supp:study-design} and \ref{supp:distance-response}.

For each response window, the seven scaled event curves formed a seven-by-19 matrix, with events in rows and cutpoints in columns. The joint estimate used all seven event curves with equal weight after RMS scaling. The first right singular vector was converted to $\phi_w$ using the sign and scale conventions in Step 2. The explained share was the squared first singular value divided by the sum of all squared singular values. The second-mode share used the squared second singular value with the same denominator.

For each leave-one-event-out fit, the omitted row was removed and the dominant pattern was re-estimated from the remaining six scaled curves. The omitted event's original distance redistribution curve, before RMS scaling, was then projected onto that pattern. Its absolute cosine with the pattern supplied the omitted-event pattern similarity. All fits and projections used the original baseline distance-percentile scale and fixed event-relative windows.

The joint-fit diagnostics showed variation in redistribution patterns beyond the dominant pattern. The second mode accounted for 28.0\% of the scaled curves' summed squares at 14 days and 26.4\% at 28 days. In the 28-day joint fit, the median pattern similarity between event curves and the dominant pattern was 0.874, with six values above 0.8. For leave-one-event-out evaluation, the minimum pattern similarity at 14 days was 0.243. The dominant patterns from the nested 14- and 28-day response windows had a cosine similarity of 0.993. Supplementary Table~\ref{tab:events} reports event-level 28-day results, and Supplementary Table~\ref{tab:seven-mode} summarizes joint-fit and leave-one-event-out diagnostics for both windows.

The explained share quantifies how strongly the scaled curves concentrate on one pattern, while pattern scores quantify direction and size. LOEO evaluates internal cross-event consistency within the cohort. Baseline placebo episodes provide a descriptive temporal reference for both this concentration and cross-event similarity.

\subsubsection{Baseline placebo comparison}
\label{supp:ordinary-calibration}

The baseline placebo comparison retained all seven events and the original 19 distance cutpoints. Each actual or placebo episode used seven reference dates, a seven-day buffer and either 14 or 28 response dates. For the actual event, the reference was $D-14$ through $D-8$, followed by the buffer $D-7$ through $D-1$ and the response beginning at $D$. Each seven-day reference contained one observation of each weekday. The episode curve was the cumulative difference between mean reference and response bin masses; all distributions retained unit mass.

Placebo onsets were $D-42$, $D-35$, $D-28$ and $D-21$ for 14-day responses, and $D-42$ and $D-35$ for 28-day responses. Each placebo onset used its own reference ending eight days before. These are all same-weekday episodes wholly contained in the original baseline period under this design. Reference and response dates were disjoint within every episode. Enumerating one placebo episode per event gave $4^7=16,384$ combinations for 14 days and $2^7=128$ for 28 days. The unit-RMS SVD and LOEO procedures were recomputed for every combination.

Mean LOEO squared pattern similarity was calculated by averaging the squared cosines between omitted-event curves and the dominant patterns estimated from the other six events. This differs from the mean LOEO pattern similarity (absolute cosine) reported for the primary analysis in Supplementary Table~\ref{tab:seven-mode}. At 14 days, the actual explained share and mean LOEO squared pattern similarity were 0.685 and 0.610, between their placebo medians of 0.581 and 0.439 and their 95th percentiles of 0.713 and 0.638. The fractions of placebo combinations reaching or exceeding the actual values were 9.77\% and 8.29\%, respectively. At 28 days, actual values were 0.699 and 0.628; the corresponding fractions were 7.81\% and 10.16\% (Supplementary Table~\ref{tab:ordinary-calibration}).

Two additional diagnostics compared internal cross-event squared pattern similarity and geographic correspondence with the placebo ensembles. Mean LOEO squared pattern similarity of the dominant pattern was 0.037 lower than that of the distance-only curve at 14 days and 0.010 higher at 28 days. The geographic diagnostic used the fixed 2020 same-state independent-pairing reference described in Supplementary Section~\ref{supp:alternative-geography}; its similarity gains were positive and overlapped the placebo values (Supplementary Table~\ref{tab:ordinary-calibration}).

Placebo episodes overlap one another, and the distance cutpoints were estimated from the full baseline period. Exceedance fractions describe positions within this placebo ensemble, conditional on the fixed percentile scale and selected event cohort. The reported ranges are empirical minima and maxima, and the exceedance fractions are descriptive summaries rather than randomization-test $p$ values.

\subsection{Geographic response models and job-earnings profiles}
\label{supp:structure-earnings}

The principal model comparison uses 2019 LODES geography. Job-earnings profiles and the fixed-geography placebo comparison retain the separately specified 2020 same-state inputs. All four reported models concern complete fitted responses evaluated with the same SVD.

\subsubsection{Response components and distance-only limit}
\label{supp:distance-benchmark}

To illustrate the two response components, suppress the window subscript and idealize the baseline density as uniform in percentile space, $p_e^{\mathrm{base}}(u)=1$. The normalized update is
\begin{equation}
p_e^{\mathrm{post}}(u)=
\frac{p_e^{\mathrm{base}}(u)\exp\{\theta_e g_e(u)+\eta_e u\}}
{\int_0^1p_e^{\mathrm{base}}(v)\exp\{\theta_e g_e(v)+\eta_e v\}\,dv}.
\label{eq:update}
\end{equation}
For small coefficients and $\bar g_e=\int_0^1g_e(v)\,dv$, the first-order cumulative response is
\begin{equation}
T_e(u)\approx-\theta_e\int_0^u\{g_e(v)-\bar g_e\}\,dv
+\frac{\eta_e}{2}u(1-u).
\end{equation}
The geographic score and distance percentile therefore provide separate response directions. Setting $\theta_e=0$ gives the distance-only limit; its first-order form peaks at $u=0.5$, where $T_e(0.5)\approx\eta_e/8$, so $\eta_e=0.1$ raises the share of trips beyond the baseline median by about 1.25 percentage points. Setting $\eta_e=0$ gives the geographic-only component. The reported comparisons use the finite probability update and measured $b_e$, not these linearized curves.

\subsubsection{Geographic model construction and numerical evaluation}
\label{supp:structural-construction}

The principal comparison used 2019 LODES main and auxiliary OD files, with at least one endpoint inside each fixed metropolitan domain. State-pair and inside/outside-city endpoint-role strata retained their observed employment masses. Within each stratum, $H_o$ and $J_d$ denote residence-end and job-end employment masses; $d_{od}$ is the great-circle distance in kilometers between Census block representative points. The occupied block sets define opportunity locations. The gravity and radiation kernels use residence-end and job-end employment masses, as in conventional commuting models \citep{morton2018boost}. In our comparison, each stratum is weighted by its observed employment total. All primary references exclude equal block identifiers at the two endpoints and normalize within each stratum before mixing by the unchanged stratum masses. Different block identifiers at the same representative coordinates remain distinct endpoints.

The uniform opportunity reference used independent uniform weights on occupied endpoints, conditioned on distinct block identifiers within each stratum. Its kernel is $K^{\mathrm{opp}}_{od}=1$ on the common support, which excludes intrazonal (same-block) pairs. Uniformity therefore concerns occupied locations, not land area, population or the mass assigned to different strata. Supplementary Table~\ref{tab:candidates} distinguishes calibrated model parameters from the event-specific response coefficients.

Gravity used
\begin{equation}
K^{\mathrm{grav}}_{od}=H_o^{a_c}J_d^{b_c}\exp(-\kappa_c d_{od}),
\qquad a_c,b_c,\kappa_c\geq 0.
\end{equation}
Its three parameters per city were estimated by stratum-conditional multinomial likelihood using observed 2019 OD counts. The uniform opportunity kernel is the $a_c=b_c=0$, $\kappa_c=0$ member of this family. The comparison therefore contrasts the fixed uniform opportunity reference with the OD-calibrated gravity reference, rather than with every possible gravity parameterization.

For radiation models, $S_{od}$ was the cumulative destination employment mass preceding $d$ when candidate destinations were ordered by distance from $o$, excluding the origin and destination blocks. Equal distances were resolved by a fixed block-identifier order. Original radiation used the choice kernel
\begin{equation}
P^{\mathrm{rad}}_{od}
=\frac{H_oJ_d}{(H_o+S_{od})(H_o+S_{od}+J_d)}.
\end{equation}
Extended radiation used \citep{yang2014limits}
\begin{equation}
P^{\mathrm{ext}}_{od}
=\frac{\big[(H_o+S_{od}+J_d)^{\alpha_c}-(H_o+S_{od})^{\alpha_c}\big](H_o^{\alpha_c}+1)}
{\big[(H_o+S_{od})^{\alpha_c}+1\big]\big[(H_o+S_{od}+J_d)^{\alpha_c}+1\big]}.
\end{equation}
Both models retained origin-generated flows $H_oP_{od}/Z_o$ and their finite-pool normalization. If $M_g$ is total destination employment in the stratum and $J_o$ is the destination-side mass of the origin block, the normalization factors were
\begin{align}
Z_o^{\mathrm{rad}}&=1-\frac{H_o}{H_o+M_g-J_o},\\
Z_o^{\mathrm{ext}}&=1-\frac{1+H_o^{\alpha_c}}{1+(H_o+M_g-J_o)^{\alpha_c}}.
\end{align}
The extended-radiation scale $\alpha_c\geq 0$ was calibrated to the same 2019 OD counts. At $\alpha_c=0$, the implementation used the normalized analytic limit with destination weights proportional to $\log\{1+J_d/(H_o+S_{od})\}$. This limit was selected in all seven cities. Each model was converted to unit mass within strata and then combined using the fixed stratum masses. Gravity retained its joint-kernel normalization, while radiation retained its constraint on origin-generated flows.

Uniform opportunity reference CDFs were evaluated exactly. Equal-block mass was removed and the remaining probabilities renormalized separately within each stratum. For gravity and radiation kernels, pools with at most 50,000 pairs of distinct blocks were enumerated; larger pools used two independent importance-sampling banks with up to 2,000,000 proposals each per city. The proposal mixed independent employment marginals (40\%), observed 2019 OD flows (40\%) and employment-weighted local-neighbor opportunities (20\%), with explicit proposal-probability correction. The local proposal used up to 64 destinations. Calibrated model parameters were fitted using the first bank, and both banks contributed equally to the reported geographic CDFs. Maximum between-bank CDF differences were 0.00118 for gravity and 0.00347 for extended radiation, within the 0.005 precision target. Original radiation remained an auxiliary calculation because its corresponding difference was 0.01082; it was not used in the principal fitted-response comparison.

Baseline reference bin masses were calibrated by the national visit denominator. Weekday-specific baseline medians were normalized to unit mass and averaged with the response dates' weekday composition to obtain $b_e$; $r_e$ was the equal-day mean of daily unit-mass response distributions. Under \cref{eq:geographic-response}, the opportunity--distance model fitted its two signed coefficients per event by minimizing the cumulative-distribution mean squared error across the 19 cutpoints:
\begin{equation}
(\widehat\theta_{e,M},\widehat\eta_{e,M})
=\arg\min_{\theta,\eta}\frac{1}{19}\sum_{k=1}^{19}
\left[\sum_{h\leq k}\{p_{e,M}(h;\theta,\eta)-r_e(h)\}\right]^2,
\label{eq:response-fit}
\end{equation}
giving the fitted curve $\widehat T_{e,M}(u_k)=\sum_{h\leq k}\{b_e(h)-p_{e,M}(h;\widehat\theta_{e,M},\widehat\eta_{e,M})\}$ and city-level CDF RMSE $100\sqrt{19^{-1}\sum_{k=1}^{19}(\widehat T_{e,M}(u_k)-T_e(u_k))^2}$ in percentage points, where $T_e(u_k)$ denotes the 28-day empirical curve. Weighted centering and SVD whitening preserved the opportunity--distance model's two-feature span. Deterministic least-squares starts included zero, a linearized solution, both fitted single-component solutions and eight fixed radial starts. Analytic derivatives were used; the exact single-component and zero-response distributions remained feasible candidates. Selected joint solutions passed a maximum-gradient tolerance of $10^{-8}$, had rank two and were not boundary solutions. The gravity and extended-radiation benchmark models fixed $\eta=0$ and fitted $\theta$; distance-only fixed $\theta=0$ and fitted $\eta$. These one-dimensional fits minimized the same cumulative-error objective in \cref{eq:response-fit}. Multistart fitting does not constitute a proof of global optimality.

To extract each model's dominant redistribution pattern using the same uncentered SVD as the empirical curves, let $\mathcal N$ denote unit-RMS normalization and stack the seven normalized fitted curves as rows of $Z_M$:
\begin{equation}
(Z_M)_{e\cdot}=\mathcal N(\widehat T_{e,M}),\qquad
Z_M=U_M\Sigma_M V_M^{\mathsf T},\qquad
\Phi_M=\mathcal N(v_{M,1}).
\label{eq:model-form}
\end{equation}
The leading right singular vector $v_{M,1}$ defines the model's dominant pattern $\Phi_M$ (with overall sign chosen for display only). The dominant-pattern calculation in \cref{eq:model-form} used the seven unit-RMS fitted curves directly. No event-specific sign was chosen from a fitted coefficient, mean distance change or similarity to the observed pattern. Reversing any subset of the seven curves leaves their Gram matrix unchanged; all 128 sign patterns were checked for every point-estimate model and the empirical curves. The dominant pattern of the opportunity--distance model captured 76.6\% of the scaled fitted curves' summed squares, with relative eigenvalue gap $(\sigma_1^2-\sigma_2^2)/\sigma_1^2=0.714$. The relative gap remained above 0.40 for the empirical pattern and all four reported model patterns in the point estimate and 1,999 device-cluster draws; no event curve had zero RMS.

For the device-cluster bootstrap, each device identifier received an independent Poisson(1) multiplier in each of 1,999 replicates (seed 2026101801). Each identifier's entire observed history formed one cluster: its multiplier remained constant across dates and metropolitan domains and was applied to its device-day trip mass before aggregation. Every replicate retained the 49 baseline dates, 28 response dates and 20 fixed distance bins for each event. Using the fixed national daily visit denominators, we rebuilt the weekday-median baseline reference $b_e$ and equal-day response distribution $r_e$, refitted the response coefficients and recomputed the empirical and model dominant patterns. All four models used identical device multipliers, preserving pairing in their differences.

The 2.5th and 97.5th percentiles of the paired differences formed nominal 95\% conditional intervals. This analysis treats device histories as independent, exchangeable sampling clusters. It targets device-sampling precision conditional on the selected seven events, their actual calendar dates, distance cutpoints, national denominators, geographic inputs and OD-calibrated model parameters. It does not quantify temporal-composition variability, new-event heterogeneity or provider selection bias. Nominal coverage for the complete fitted/SVD statistic was not independently validated, and the analysis does not provide independent confirmation of model selection. Point estimates for the four reported models appear in \cref{tab:benchmark}, city-level CDF RMSEs in Supplementary Table~\ref{tab:classical-city-errors}, and paired differences for both endpoints in Supplementary Table~\ref{tab:classical-contrasts}.

\subsubsection{Alternative 2020 same-state geography}
\label{supp:alternative-geography}

The alternative independent-pairing and observed-pairing curves were constructed on common 2020 same-state support. The analysis used the JT00 main files from the 2020 LODES version 8 data, which contain same-state home--work commuting flows \citep{uscensus_lodes8_data}. A flow was retained when at least one end lay in the metropolitan domain. Endpoints were located using the 2020 Census block coordinates in the LODES crosswalks. Chicago's metropolitan domain includes Illinois and Indiana counties, so both states' main files were included. Cross-state auxiliary flows were outside the same-state support used throughout this analysis. Retained flows had complete coordinate coverage in all seven cities.

The source filenames were \texttt{STATE\_od\_main\_JT00\_2020.csv.gz} and \texttt{STATE\_xwalk.csv.gz}, with \texttt{STATE} taking the lowercase values \texttt{la}, \texttt{fl}, \texttt{mi}, \texttt{il}, \texttt{in} and \texttt{sc}. These files supplied the job counts and endpoint coordinates for the independent-pairing and observed-pairing calculations.

Within each city and state, retained flows were divided into three endpoint roles: both endpoints inside the city, only the residence endpoint inside, and only the job endpoint inside. Total role mass and the marginal job-count weights and coordinates of residence and job endpoints supplied the independent sampling. Two million draws per city were allocated across state--role groups in proportion to their job counts. Each sampled pair carried its group's mass divided by the number of draws in that group. Conditioning on state preserved same-state support for Chicago as well as the single-state domains.

The sampling used NumPy's \texttt{default\_rng} generator \citep{harris2020numpy} with seed 20260828 for Lake Charles, Pensacola, Detroit and New Orleans, processed in that order. A separately initialized generator with seed 20260908 was used for Chicago, Charleston and Miami, also processed in the listed order. Both sequences used the same endpoint-sampling rule.

Distances between the sampled endpoints were measured as great-circle distances and assigned to the fixed 19 baseline cutpoints described in Supplementary Section~\ref{supp:distance-response}. A distance equal to a cutpoint was assigned to the lower bin. Normalized bin masses $m_e(h)$ gave unfitted references $C_e(u_k)=u_k-\sum_{h\leq k}m_e(h)$. Each city curve was normalized to unit RMS; the equal-city mean was then normalized again.

For the observed-pairing comparison, the original LODES pairings were weighted by their total job counts. These curves used the same geographic support, cutpoints, cumulative conversion and citywise normalization as the alternative independent-pairing curves.

Supplementary Table~\ref{tab:legacy-candidates} reports the alternative seven-city squared pattern similarities and their contrasts. The corresponding city-specific gains of independent pairing over distance-only were $-0.107$ and $-0.086$ for Charleston at 14 and 28 days, respectively, and $-0.055$ and $-0.034$ for New Orleans. All other city--window gains were positive.

\subsubsection{Job-earnings categories and distance profiles}
\label{supp:earnings-details}

The job-earnings analysis used observed LODES home--work commuting flows. For the 2020 inputs, low (SE01), middle (SE02) and high (SE03) job earnings corresponded to monthly earnings of \$1,250 or less, \$1,251--\$3,333, and more than \$3,333, respectively \citep{uscensus_lodes_schema}. Category counts satisfied the identity S000 = SE01 + SE02 + SE03 for the retained flows.

Within each city, each category's bin masses were divided by that category's total job count before calculating $P_{e,s}(k)$ and $h_{e,s}(k)$ as defined in Step 3. Each earnings category was therefore normalized by its total job count across all distance bins. The share in the longest quartile of baseline trip distances is the sum of the shares in bins 16--20, and the high-minus-low difference multiplies the difference in shares by 100.

The category-specific shares in the longest quartile of baseline trip distances underlying the contrast in \cref{fig:wage}B ranged across cities from 42.6\% to 62.8\% for flows to low-earnings jobs and from 48.8\% to 69.5\% for flows to high-earnings jobs.

\subsection{Analysis of residential and visited socioeconomic contexts}
\label{supp:context-analysis}

The analysis of residential and visited socioeconomic contexts used the seven metropolitan domains, with windows, observation rules and estimators fixed before inspecting context outcomes. The Home Location months were June 2020 for Laura and Sally, April 2021 for Detroit, June 2021 for Ida, July 2022 for Ian, April 2023 for Chicago and March 2024 for Miami. Each complete pre-event month preceded the baseline period. Candidate device identifiers were resolved against the complete monthly product; identifiers with multiple home CBG labels were not assigned a preferred label. The accepted home CBG had to fall inside the event's metropolitan domain.

All source parts for the calendar date before, on and after each target local date were read. Visits used the original non-home, 10--600-minute eligibility rule and the provider's encoded local date. Duplicate device--UTC-time--place records across these inputs were collapsed. If duplicate records disagreed on destination CBG, their neighborhood-income attribute remained unmatched. Residential location was represented at the reported CBG level.

Reported 12-digit residential and destination CBG identifiers from VeraSet were linked directly to fixed 2010-vintage 2015--2019 ACS five-year B19013 estimates without a census-vintage crosswalk. Nonpositive, sentinel or unmatched CBG records were treated as missing rather than imputed; visit-level income matching reached 85.4--97.8\% across all 21 event-windows, including 94.6--97.8\% across the 2022--2024 events (Charleston, Chicago and Miami). On each observed device-day, matched visits contributed equally to mean log neighborhood income; days with no income-matched visits supplied no daily mean. Available daily means received equal weights within the window. Devices with valid home income, at least two observed days, and at least 80\% income-matched eligible visits in each window formed the primary three-window panel. Each accepted device had the same residential value $X_j$ in all windows.

The extraction covered all 147 event-dates. Across event-windows, 85.4--97.8\% of eligible visits from observed home-labeled devices matched a valid neighborhood-income value. Supplementary Table~\ref{tab:context-support} reports the number of devices with a pre-event home location, observed devices, panel retention and the final primary panel. Unobserved device--window values were treated as missing. Primary-panel estimates describe devices meeting the same observation and matching criteria in all three windows.

For each window $w$, we calculated
\begin{equation}
s_w=\frac{\mathrm{SD}(Y_w)}{\mathrm{SD}(X)},\qquad
\beta_w=\frac{\mathrm{Cov}(X,Y_w)}{\mathrm{Var}(X)},\qquad
\delta_w=\frac{\mathrm{mean}_j|Y_{j,w}-\bar X|}{\mathrm{SD}(X)}.
\end{equation}
Here $\bar X$ is the fixed panel's mean residential socioeconomic context. The three measures are the dispersion ratio, the residential--visited context slope and the mean absolute deviation from the panel's residential mean. The same panel supplied all windows. A percentage change in the geometric-mean visited socioeconomic context was $100[\exp\{\bar Y_{\mathrm{post}}-\bar Y_{\mathrm{late}}\}-1]$, where the subscripts denote the post-event and late baseline weeks. Tercile contrasts were also reported in log points, defined as 100 times the change in mean visited socioeconomic context on the log-income scale.

For each statistic, the difference-in-differences was the change from the late baseline week to the post-event week minus the change from the early to the late baseline week. Both changes cover 35 days between corresponding weekdays; the baseline change provides a weekday-matched descriptive temporal reference. Residential income terciles were defined using the device-weighted distribution of home-neighborhood median household income among devices observed in the late baseline week with valid home income, before applying any post-event retention rule. These terciles are separate from the LODES job-earnings categories.

The bootstrap resampled home CBGs with replacement 1,000 times and carried the complete sampled device sets across all windows and terciles. Devices retained equal weights, so larger sampled CBGs contributed their larger device counts. Pointwise 95\% percentile intervals used the 2.5th and 97.5th percentiles, conditional on the fixed ACS neighborhood-income attributes. The base seed was 20261011, with deterministic event/panel offsets. The anchor $\bar X$ for $\delta_w$ remained fixed at the original panel's residential mean across replicates; residential dispersion was recomputed.

The stricter panel required at least three observed days and 90\% matched visits in each window. It retained 1,867, 26,663, 7,439, 5,449, 1,233, 624 and 1,575 devices in the event order of Supplementary Table~\ref{tab:context-support}. The broader late-baseline/post-event panel applied the original two-day, 80\% rules only to those two windows, retaining 4,359, 50,027, 15,268, 10,754, 2,326, 1,898 and 10,414 devices.

Detroit's post-event change in the geometric-mean visited socioeconomic context was $-1.40$\% in the primary panel, $-1.38$\% in the stricter panel and $-1.38$\% in the broader pair; Pensacola's corresponding changes were $-2.07$\%, $-2.08$\% and $-2.00$\%. For the stricter panel, the high-minus-low difference-in-differences remained negative in Detroit ($-1.63$ log points; 95\% interval: $-2.98$ to $-0.23$) and New Orleans ($-6.43$; 95\% interval: $-9.05$ to $-3.50$). Supplementary Table~\ref{tab:context-contrasts} reports the primary panel difference-in-differences for every event, Supplementary Table~\ref{tab:context-group-intervals} reports the corresponding residential income tercile contrasts shown in \cref{fig:context}C, and Supplementary Table~\ref{tab:context-levels} reports the underlying three-window levels and both raw changes (late minus early baseline, and post-event minus late baseline) for all seven primary panels. In Detroit, raw post-event changes agreed in direction with the difference-in-differences (slope $-0.0170$, 95\% interval: $-0.0231$ to $-0.0105$; mean absolute deviation $+0.0073$, 95\% interval: $0.0025$ to $0.0118$; high-minus-low tercile contrast $-1.97$ log points, 95\% interval: $-2.67$ to $-1.24$). In New Orleans, raw post-event changes moved in the same converging direction for the slope ($-0.0162$, 95\% interval: $-0.0306$ to $-0.0024$), low-income tercile ($+1.51$ log points, 95\% interval: $0.23$ to $2.84$) and high-minus-low contrast ($-2.03$ log points, 95\% interval: $-3.58$ to $-0.52$), whereas the raw post-event intervals for the dispersion ratio ($-0.0122$, $-0.0254$ to $0.0002$) and mean absolute deviation ($-0.0057$, $-0.0141$ to $0.0026$) spanned zero after rising during the preceding baseline interval ($+0.0154$ and $+0.0141$, respectively). In Detroit, a flatter residential--visited context slope coexisted with a larger mean absolute deviation from the panel's residential mean; in New Orleans, both the slope and that deviation decreased. These contrasts distinguish changes in dispersion, in the slope and in the deviation from the panel's residential mean.

For the descriptive event-level comparison with distance redistribution, we projected each days-21--27 distance redistribution curve onto the fixed primary 28-day dominant pattern. This supplied a same-week pattern score, distinct from the full-window $A_e$. Across all seven events, its association with the change in $\beta$ from the late baseline week to the post-event week, $\Delta\beta$, had Pearson $r=0.348$ and Spearman $\rho=0.286$. Leave-one-event-out Pearson correlations ranged from $-0.318$ to $0.626$. Using the difference-in-differences in $\beta$ gave $r=0.562$ and $\rho=0.500$. These descriptive associations compare city-level distance redistribution with context changes in the corresponding retained residential panels.

\setcounter{table}{0}
\renewcommand{\thetable}{S\arabic{table}}

\begin{table}[htbp]
\centering
\caption{Event dates and metropolitan domains. Dates are the local event dates $D$ used throughout the analysis. County FIPS codes specify each metropolitan domain; the last column summarizes the documented hazard setting. CDT and EDT denote the local daylight-saving time zones at $D$.}
\label{tab:study-domains}
\small
\setlength{\tabcolsep}{4pt}
\renewcommand{\arraystretch}{1.12}
\begin{tabularx}{\textwidth}{@{}>{\raggedright\arraybackslash}p{1.0in}>{\raggedright\arraybackslash}p{0.78in}>{\raggedright\arraybackslash}p{1.35in}Y@{}}
\toprule
Event / city & Local $D$ & County FIPS & Documented event setting \\
\midrule
Laura / Lake Charles & \mbox{2020-08-27} (CDT) & 22019 & Southwestern Louisiana landfall; the center passed near Lake Charles on 27 August \citep{pasch2021laura}. \\[0.5em]
Detroit flood & \mbox{2021-06-26} (EDT) & 26099, 26125, 26163 & Metro Detroit flooding during 25--27 June, with major roadway flooding by the morning of 26 June \citep{nws2021detroit}. \\[0.5em]
Ida / New Orleans & \mbox{2021-08-29} (CDT) & 22051, 22071, 22075, 22087, 22089, 22093, 22095 & Southeastern Louisiana landfall; the track passed between Houma and New Orleans \citep{beven2022ida}. \\[0.5em]
Sally / Pensacola & \mbox{2020-09-16} (CDT) & 12033, 12113 & Alabama landfall with wind and flooding impacts across the western Florida Panhandle \citep{berg2021sally}. \\[0.5em]
Chicago flood & \mbox{2023-07-02} (CDT) & 17031, 17043, 17089, 17093, 17097, 17111, 17197, 18089, 18127 & Flash flooding in Chicago and nearby suburbs on 2 July, with the worst impacts on the west and southwest sides of Chicago and in nearby suburbs \citep{nws2023chicago}. \\[0.5em]
Ian / Charleston & \mbox{2022-09-30} (EDT) & 45015, 45019, 45035 & Coastal South Carolina wind and storm-surge impacts; landfall near Georgetown on 30 September \citep{bucci2026ian}. \\[0.5em]
South Florida flood / Miami & \mbox{2024-06-12} (EDT) & 12011, 12086, 12099 & Flooding during 11--13 June, concentrated in northern Miami-Dade and southern Broward metro areas \citep{nws2025southflorida}. \\
\bottomrule
\end{tabularx}
\end{table}

\begin{table}[htbp]
\centering
\caption{Seven-event inventory and 28-day summaries using the jointly estimated dominant redistribution pattern. $A_e$ is the pattern score and $|\cos|$ the pattern similarity. Events are ordered by decreasing 28-day pattern similarity.}
\label{tab:events}
\begin{tabularx}{\textwidth}{Y r r r}
\toprule
Event & $A_e$ (pp) & $|\cos|$ & RMS residual (pp) \\
\midrule
Laura / Lake Charles & 8.923 & 0.974 & 2.096 \\
Detroit flood & 3.116 & 0.931 & 1.219 \\
Ida / New Orleans & 4.417 & 0.915 & 1.947 \\
Sally / Pensacola & $-2.352$ & 0.874 & 1.309 \\
Chicago flood & 0.692 & 0.831 & 0.464 \\
Ian / Charleston & $-1.179$ & 0.802 & 0.877 \\
South Florida flood / Miami & 0.498 & 0.445 & 1.004 \\
\bottomrule
\end{tabularx}
\end{table}

\begin{table}[ht]
\centering
\caption{Seven-event explained shares and pattern-similarity diagnostics.}
\label{tab:seven-mode}
\begin{tabularx}{\textwidth}{Y r r}
\toprule
Statistic & 14 days & 28 days \\
\midrule
Explained share (dominant pattern) & 0.666 & 0.707 \\
Second-mode share & 0.280 & 0.264 \\
Mean leave-one-event-out $|\cos|$ & 0.713 & 0.751 \\
Median leave-one-event-out $|\cos|$ & 0.861 & 0.789 \\
Minimum leave-one-event-out $|\cos|$ & 0.243 & 0.348 \\
Median joint-fit $|\cos|$ & 0.932 & 0.874 \\
Minimum joint-fit $|\cos|$ & 0.325 & 0.445 \\
\bottomrule
\end{tabularx}
\end{table}

\begin{table}[ht]
\centering
\caption{Parameter configurations for the four models in \cref{tab:benchmark}. Model parameters were calibrated to 2019 OD counts and held fixed during response fitting. Response coefficients were fitted separately for each event using the same CDF-error objective. All geographic references exclude intrazonal (same-block) pairs and use fixed stratum masses.}
\label{tab:candidates}
\small
\begin{tabularx}{\textwidth}{Y r r}
\toprule
Model & \shortstack{Calibrated model\\parameters per city} & \shortstack{Event-specific response\\coefficients} \\
\midrule
Distance-only & 0 & 1 \\
Gravity & 3 & 1 \\
Extended radiation & 1 & 1 \\
Opportunity--distance & 0 & 2 \\
\bottomrule
\end{tabularx}
\end{table}
\FloatBarrier

\begin{table}[ht]
\centering
\caption{Baseline placebo comparison. Each episode has a seven-day reference and seven-day buffer. Placebo ranges are empirical minima and maxima over all available combinations. LOEO comparisons use mean squared pattern similarity. Geographic similarity uses the 2020 same-state independent-pairing reference in Supplementary Section~\ref{supp:alternative-geography}.}
\label{tab:ordinary-calibration}
\small
\begin{tabularx}{\textwidth}{Y r r r r}
\toprule
Statistic & Days & Actual & Placebo median & Placebo range \\
\midrule
Explained share & 14 & 0.685 & 0.581 & [0.374, 0.828] \\
Explained share & 28 & 0.699 & 0.568 & [0.458, 0.729] \\
Mean LOEO squared pattern similarity & 14 & 0.610 & 0.439 & [0.000, 0.781] \\
Mean LOEO squared pattern similarity & 28 & 0.628 & 0.435 & [0.003, 0.673] \\
LOEO gain over distance-only & 14 & $-0.037$ & $-0.053$ & [$-0.481$, 0.668] \\
LOEO gain over distance-only & 28 & $+0.010$ & $-0.087$ & [$-0.454$, 0.157] \\
Geographic similarity gain (2020 reference) & 14 & 0.063 & 0.081 & [$-0.206$, 0.200] \\
Geographic similarity gain (2020 reference) & 28 & 0.101 & 0.110 & [$-0.188$, 0.175] \\
\bottomrule
\end{tabularx}
\end{table}

\begin{table}[ht]
\centering
\caption{Data coverage for the analysis of residential and visited socioeconomic contexts. The home cohort contains devices with a pre-event inferred home location. Observed counts require valid home income. Panel retention is the share of devices observed in the late baseline week that were also observed in the post-event week. The primary panel additionally meets the two-day and 80\% visit-matching rules in all three windows.}
\label{tab:context-support}
\small
\setlength{\tabcolsep}{4pt}
\begin{tabularx}{\textwidth}{Y r r r r r r}
\toprule
City & \shortstack{Home\\cohort} & \shortstack{Early baseline\\observed} & \shortstack{Late baseline\\observed} & \shortstack{Post-event\\observed} & \shortstack{Panel\\retention (\%)} & \shortstack{Primary\\panel} \\
\midrule
Lake Charles & 24,063 & 10,782 & 10,220 & 9,498 & 77.5 & 3,335 \\
Detroit & 300,197 & 126,095 & 92,370 & 95,612 & 75.5 & 41,777 \\
New Orleans & 92,545 & 37,086 & 31,893 & 28,424 & 72.6 & 12,726 \\
Pensacola & 57,625 & 26,981 & 25,241 & 22,759 & 78.1 & 8,653 \\
Chicago & 583,332 & 178,329 & 52,945 & 12,504 & 9.1 & 1,849 \\
Charleston & 95,173 & 25,336 & 22,169 & 8,311 & 21.9 & 1,290 \\
Miami & 770,845 & 168,646 & 198,767 & 194,709 & 40.2 & 4,894 \\
\bottomrule
\end{tabularx}
\end{table}
\FloatBarrier

\begin{table}[ht]
\centering
\caption{Difference-in-differences in socioeconomic-context measures for the primary three-window panels: the change from the late baseline week to the post-event week minus the change from the early to the late baseline week. Brackets give pointwise 95\% home-CBG cluster-bootstrap intervals. Changes in mean visited socioeconomic context are in log points; $\beta$, $s$ and $\delta$ are defined in Supplementary Section~\ref{supp:context-analysis}.}
\label{tab:context-contrasts}
\small
\setlength{\tabcolsep}{4pt}
\begin{tabularx}{\textwidth}{Y r r r r}
\toprule
City & \shortstack{Mean visited context\\(log points)} & \shortstack{Residential--visited\\slope $\beta$} & \shortstack{Dispersion\\ratio $s$} & \shortstack{Mean absolute\\deviation $\delta$} \\
\midrule
Lake Charles & \shortstack[r]{$5.67$\\$[3.55,7.83]$} & \shortstack[r]{$0.0156$\\$[-0.0446,0.0720]$} & \shortstack[r]{$0.0254$\\$[-0.0352,0.0825]$} & \shortstack[r]{$-0.0234$\\$[-0.0570,0.0077]$} \\[0.5em]
Detroit & \shortstack[r]{$-1.17$\\$[-1.65,-0.68]$} & \shortstack[r]{$-0.0129$\\$[-0.0237,-0.0011]$} & \shortstack[r]{$-0.0016$\\$[-0.0118,0.0081]$} & \shortstack[r]{$0.0092$\\$[0.0013,0.0164]$} \\[0.5em]
New Orleans & \shortstack[r]{$0.43$\\$[-0.46,1.51]$} & \shortstack[r]{$-0.0330$\\$[-0.0560,-0.0119]$} & \shortstack[r]{$-0.0277$\\$[-0.0485,-0.0067]$} & \shortstack[r]{$-0.0198$\\$[-0.0345,-0.0061]$} \\[0.5em]
Pensacola & \shortstack[r]{$-2.06$\\$[-2.98,-1.11]$} & \shortstack[r]{$0.0136$\\$[-0.0173,0.0499]$} & \shortstack[r]{$-0.0200$\\$[-0.0513,0.0103]$} & \shortstack[r]{$0.0191$\\$[-0.0033,0.0428]$} \\[0.5em]
Chicago & \shortstack[r]{$-1.08$\\$[-3.35,1.37]$} & \shortstack[r]{$-0.0063$\\$[-0.0589,0.0475]$} & \shortstack[r]{$0.0005$\\$[-0.0565,0.0544]$} & \shortstack[r]{$-0.0028$\\$[-0.0417,0.0320]$} \\[0.5em]
Charleston & \shortstack[r]{$-1.30$\\$[-4.94,1.89]$} & \shortstack[r]{$-0.0586$\\$[-0.1482,0.0304]$} & \shortstack[r]{$-0.0392$\\$[-0.1205,0.0425]$} & \shortstack[r]{$-0.0115$\\$[-0.0711,0.0515]$} \\[0.5em]
Miami & \shortstack[r]{$-0.27$\\$[-1.99,1.30]$} & \shortstack[r]{$-0.0113$\\$[-0.0464,0.0258]$} & \shortstack[r]{$-0.0131$\\$[-0.0461,0.0195]$} & \shortstack[r]{$-0.0119$\\$[-0.0377,0.0126]$} \\
\bottomrule
\end{tabularx}
\end{table}
\FloatBarrier

\begin{table}[htbp]
\centering
\caption{Paired complete-response differences: opportunity--distance model minus each benchmark model in \cref{tab:benchmark}. Gravity and extended radiation use their single-coefficient ($\theta$-only) versions. Squared pattern similarity $E_M$ uses the common SVD definition; RMSE differences are in percentage points, with negative values indicating lower error. Conditional intervals span the 2.5th--97.5th percentiles of 1,999 paired device-cluster Poisson bootstrap draws at fixed calendar dates, with distance cutpoints, national denominators and geographic inputs held fixed.}
\label{tab:classical-contrasts}
\small
\setlength{\tabcolsep}{4pt}
\begin{tabularx}{\textwidth}{Y r r r r}
\toprule
Comparator & \shortstack{Pattern-similarity\\difference} & \shortstack{95\% conditional\\interval} & \shortstack{RMSE\\difference} & \shortstack{95\% conditional\\interval} \\
\midrule
Distance-only & $0.1607$ & $[0.0809,0.1985]$ & $-0.6647$ & $[-0.6964,-0.6366]$ \\
Gravity & $0.0241$ & $[-0.0103,0.0561]$ & $-0.4900$ & $[-0.5313,-0.4621]$ \\
Extended radiation & $0.0681$ & $[0.0479,0.1222]$ & $-0.6560$ & $[-0.7264,-0.6046]$ \\
\bottomrule
\end{tabularx}
\end{table}

\begin{table}[htbp]
\centering
\caption{City-level CDF RMSE in percentage points for the four models in \cref{tab:benchmark}. The opportunity--distance model fits two response coefficients per event; each benchmark model fits one. All seven events are retained, and the final row is their unweighted mean.}
\label{tab:classical-city-errors}
\small
\begin{tabularx}{\textwidth}{Y r r r r}
\toprule
Event & Distance-only & Gravity & \shortstack{Extended\\radiation} & \shortstack{Opportunity--\\distance} \\
\midrule
Laura / Lake Charles & 5.284 & 4.202 & 3.410 & 3.051 \\
Detroit flood & 2.418 & 1.774 & 1.539 & 0.949 \\
Ida / New Orleans & 1.041 & 1.208 & 2.360 & 0.902 \\
Sally / Pensacola & 0.487 & 0.610 & 1.098 & 0.457 \\
Chicago flood & 0.094 & 0.336 & 0.820 & 0.064 \\
Ian / Charleston & 1.337 & 1.351 & 1.463 & 1.319 \\
South Florida flood / Miami & 1.119 & 1.075 & 1.027 & 0.384 \\
\midrule
Mean & 1.683 & 1.508 & 1.674 & 1.018 \\
\bottomrule
\end{tabularx}
\end{table}

\begin{table}[htbp]
\centering
\caption{Alternative geographic comparison using 2020 same-state residence--workplace geography. Curves are unfitted geographic references, each compared with the corresponding empirical dominant pattern by squared pattern similarity. These fixed geographic references are used in the baseline placebo comparison; the principal model comparison uses the separately specified 2019 state-pair support.}
\label{tab:legacy-candidates}
\begin{tabular}{lcc}
\toprule
Reference curve & 14 days & 28 days \\
\midrule
Distance-only benchmark & 0.727 & 0.751 \\
Independent-pairing curve & 0.866 & 0.888 \\
Observed-pairing curve & 0.777 & 0.807 \\
\midrule
Independent pairing minus distance-only & $+0.139$ & $+0.137$ \\
Observed pairing minus independent pairing & $-0.090$ & $-0.081$ \\
\bottomrule
\end{tabular}
\end{table}

\begin{table}[!htbp]
\centering
\caption{Difference-in-differences in mean visited socioeconomic context by residential income tercile, corresponding to \cref{fig:context}C. Values are estimates in log points, with pointwise 95\% home-CBG cluster-bootstrap intervals in brackets. The difference-in-differences subtracts the change from the early to the late baseline week from the change from the late baseline week to the post-event week. Each city uses the same primary panel across all three windows; residential income terciles are defined by home-neighborhood median household income.}
\label{tab:context-group-intervals}
\small
\renewcommand{\arraystretch}{1.25}
\begin{tabularx}{\textwidth}{Y r r r}
\toprule
City & Low & Middle & High \\
\midrule
Lake Charles & \shortstack[r]{$4.18$\\$[0.42,8.78]$} & \shortstack[r]{$4.23$\\$[1.35,7.08]$} & \shortstack[r]{$8.67$\\$[5.16,12.25]$} \\
Detroit & \shortstack[r]{$-0.56$\\$[-1.42,0.26]$} & \shortstack[r]{$-0.89$\\$[-1.67,-0.08]$} & \shortstack[r]{$-1.94$\\$[-2.80,-1.12]$} \\
New Orleans & \shortstack[r]{$3.03$\\$[1.11,4.83]$} & \shortstack[r]{$0.21$\\$[-1.36,1.90]$} & \shortstack[r]{$-1.28$\\$[-2.75,0.32]$} \\
Pensacola & \shortstack[r]{$-3.10$\\$[-4.81,-1.46]$} & \shortstack[r]{$-1.49$\\$[-2.94,-0.08]$} & \shortstack[r]{$-1.68$\\$[-3.38,0.38]$} \\
Chicago & \shortstack[r]{$0.24$\\$[-4.02,4.72]$} & \shortstack[r]{$-1.94$\\$[-5.79,2.07]$} & \shortstack[r]{$-1.23$\\$[-5.17,2.65]$} \\
Charleston & \shortstack[r]{$2.82$\\$[-4.20,9.57]$} & \shortstack[r]{$-5.05$\\$[-11.61,1.02]$} & \shortstack[r]{$-0.95$\\$[-7.08,5.25]$} \\
Miami & \shortstack[r]{$1.13$\\$[-1.35,3.56]$} & \shortstack[r]{$-0.90$\\$[-3.48,1.78]$} & \shortstack[r]{$-1.57$\\$[-5.14,2.06]$} \\
\bottomrule
\end{tabularx}
\end{table}
\FloatBarrier

\begin{table}[!htbp]
\centering
\caption{Three-window levels and raw changes for the primary three-window panels underlying Supplementary Table~\ref{tab:context-contrasts}. Early baseline covers $D-49$ to $D-43$, late baseline $D-14$ to $D-8$, and post-event $D+21$ to $D+27$. Measures are mean visited log neighborhood income ($\bar Y$), residential--visited context slope ($\beta$), dispersion ratio ($s$), and scaled mean absolute deviation from the panel's residential mean ($\delta$). Entries in the last two columns are raw changes (late minus early baseline, and post-event minus late baseline); subtracting the former from the latter yields the difference-in-differences in Supplementary Table~\ref{tab:context-contrasts}.}
\label{tab:context-levels}
\footnotesize
\setlength{\tabcolsep}{4pt}
\renewcommand{\arraystretch}{1.04}
\begin{tabularx}{\textwidth}{Y r r r r r}
\toprule
City / metric & Early & Late & Post & Late $-$ Early & Post $-$ Late \\
\midrule
Lake Charles: $\bar Y$ & 10.8997 & 10.8827 & 10.9224 & $-0.0170$ & $+0.0397$ \\
Lake Charles: $\beta$ & 0.0955 & 0.0770 & 0.0740 & $-0.0186$ & $-0.0029$ \\
Lake Charles: $s$ & 0.6400 & 0.6440 & 0.6735 & $+0.0040$ & $+0.0294$ \\
Lake Charles: $\delta$ & 0.5149 & 0.5251 & 0.5119 & $+0.0102$ & $-0.0132$ \\[0.3em]
Detroit: $\bar Y$ & 11.0541 & 11.0517 & 11.0376 & $-0.0024$ & $-0.0141$ \\
Detroit: $\beta$ & 0.3011 & 0.2969 & 0.2799 & $-0.0042$ & $-0.0170$ \\
Detroit: $s$ & 0.6610 & 0.6578 & 0.6529 & $-0.0032$ & $-0.0049$ \\
Detroit: $\delta$ & 0.5604 & 0.5585 & 0.5658 & $-0.0019$ & $+0.0073$ \\[0.3em]
New Orleans: $\bar Y$ & 10.8747 & 10.8736 & 10.8768 & $-0.0011$ & $+0.0032$ \\
New Orleans: $\beta$ & 0.1754 & 0.1922 & 0.1760 & $+0.0169$ & $-0.0162$ \\
New Orleans: $s$ & 0.6494 & 0.6649 & 0.6527 & $+0.0154$ & $-0.0122$ \\
New Orleans: $\delta$ & 0.4894 & 0.5035 & 0.4978 & $+0.0141$ & $-0.0057$ \\[0.3em]
Pensacola: $\bar Y$ & 10.9246 & 10.9243 & 10.9035 & $-0.0002$ & $-0.0209$ \\
Pensacola: $\beta$ & 0.2772 & 0.2693 & 0.2751 & $-0.0079$ & $+0.0058$ \\
Pensacola: $s$ & 0.8379 & 0.8416 & 0.8254 & $+0.0038$ & $-0.0162$ \\
Pensacola: $\delta$ & 0.7422 & 0.7400 & 0.7570 & $-0.0022$ & $+0.0169$ \\[0.3em]
Chicago: $\bar Y$ & 11.2234 & 11.2203 & 11.2064 & $-0.0031$ & $-0.0139$ \\
Chicago: $\beta$ & 0.2594 & 0.2559 & 0.2460 & $-0.0035$ & $-0.0099$ \\
Chicago: $s$ & 0.7049 & 0.7054 & 0.7065 & $+0.0005$ & $+0.0011$ \\
Chicago: $\delta$ & 0.5589 & 0.5674 & 0.5732 & $+0.0086$ & $+0.0057$ \\[0.3em]
Charleston: $\bar Y$ & 10.9627 & 10.9879 & 11.0000 & $+0.0252$ & $+0.0122$ \\
Charleston: $\beta$ & 0.2968 & 0.3175 & 0.2796 & $+0.0207$ & $-0.0379$ \\
Charleston: $s$ & 0.9438 & 0.9405 & 0.8982 & $-0.0032$ & $-0.0424$ \\
Charleston: $\delta$ & 0.7451 & 0.7346 & 0.7126 & $-0.0105$ & $-0.0220$ \\[0.3em]
Miami: $\bar Y$ & 10.9840 & 10.9871 & 10.9874 & $+0.0031$ & $+0.0004$ \\
Miami: $\beta$ & 0.2397 & 0.2588 & 0.2665 & $+0.0190$ & $+0.0078$ \\
Miami: $s$ & 0.7246 & 0.7302 & 0.7228 & $+0.0057$ & $-0.0074$ \\
Miami: $\delta$ & 0.5675 & 0.5699 & 0.5605 & $+0.0025$ & $-0.0094$ \\
\bottomrule
\end{tabularx}
\end{table}
\FloatBarrier

\begingroup
\raggedright

\endgroup